\documentclass[11pt]{article}
\usepackage[margin=1in]{geometry}
\usepackage[T1]{fontenc}
\usepackage{lmodern}
\usepackage{microtype}
\usepackage{graphicx}
\usepackage{booktabs}
\usepackage{longtable}
\usepackage{array}
\usepackage{siunitx}
\usepackage{amsmath}
\usepackage{setspace}
\usepackage{xcolor}
\usepackage{caption}
\usepackage{float}
\usepackage{fvextra}
\usepackage[authoryear,round]{natbib}
\usepackage[colorlinks=true,linkcolor=black,citecolor=black,urlcolor=black]{hyperref}
\newcommand{\fignote}[1]{\par\vspace{4pt}\begin{minipage}{\textwidth}\footnotesize\textit{Notes:} #1\end{minipage}}

\title{The Reach of AI at Work:\\Evidence from Large-Scale US Worker Interviews}
\author{Dita Eckardt\thanks{Department of Economics, University of Warwick. Email: dita.eckardt@warwick.ac.uk.} \and Friedrich Geiecke\thanks{Department of Methodology, London School of Economics and Political Science. Email: f.c.geiecke@lse.ac.uk.}}
\date{December 26, 2026}

\begin{document}
\maketitle
\thispagestyle{empty}
\begin{abstract}
\noindent To understand how AI is changing the nature of work, it is essential to measure whether and why workers use AI for the key tasks in their jobs. This \emph{reach} of AI is difficult to assess across the labor market. Predefined survey questions cannot cover the full range of tasks that each worker performs, and chatbot usage logs capture only workers who already use AI. We use AI-led qualitative interviews at scale to learn about US workers' tasks and AI use in all major occupational groups. First, AI use is widespread, but most workers currently use AI for only a small share of their key tasks. More than half of US workers use AI for at most one tenth of their key tasks. Second, AI mostly works alongside workers. Full automation is rare, and workers use AI to improve quality and overcome knowledge gaps, not only to save time or effort. Third, the reasons for doing tasks without AI are diverse. Across a wide range of occupations, workers point to capability limits, physical tasks, the need for human interaction, and institutional access restrictions.

\medskip
\noindent\textbf{Keywords:} artificial intelligence, technological change, automation, tasks, occupations, labor markets, qualitative interviews, large language models

\noindent\textbf{JEL Codes:} J24, O33, C83
\end{abstract}
\vspace{0.5em}
\noindent {\footnotesize This work was supported by the Centre for Competitive Advantage in the Global Economy (CAGE), funded by the Economic and Social Research Council (ESRC), Grant Number [ES/Z504701/1].}
\newpage
\setcounter{page}{1}

\section{Introduction}
Artificial intelligence (AI) has advanced rapidly and is changing the nature of work. What labor markets will look like in the near- and medium-term future is, however, far from settled. Progress in AI matters, but a technology changes work only to the extent to which it is used. In standard models of the labor market, the effects of a technology on wages, employment and productivity depend on the tasks for which it is used and on whether it replaces or augments workers in those tasks \citep{AcemogluAutor2011,AcemogluRestrepo2018,Acemoglu2025}. Assessing the effects of AI therefore requires evidence on both for the key tasks that each worker performs. Since a technology is adopted in a task when its gains outweigh its costs, the reasons why workers use AI are informative about the nature of these gains.

To understand how AI technology may diffuse through the economy, the current reasons for \emph{not} using AI matter as well, because non-use remains widespread. Fewer than half of US workers used generative AI for their job in May 2026 \citep{Bick2026}. Whether and how quickly AI spreads to the remaining workers and tasks depends on why it is not used today. AI may not be able to do the task, workers may lack access, know-how or permission, or workers may prefer not to use it. Understanding which of these reasons matters is key to knowing how further progress in the technology may extend the reach of AI.

Measuring \emph{where and how} AI is used and \emph{why} it is or is not used poses several challenges. The set of potential work tasks is vast, and any one worker performs only some of them. A traditional closed-ended survey can ask about AI use for a predefined subset of these tasks and about reasons for using or not using AI only through a list of answer options that the researcher specifies. This assumes that the reasons are already known. It may also lead workers to endorse suggested reasons that they would not have named themselves, while reasons that are missing from the list go unreported.\footnote{Chat logs from AI platforms are another source of information on AI use. They show what users ask AI, but they say nothing about the tasks for which workers do not use it or why, and they relate conversations to occupations only indirectly, through noisy mappings of conversations to tasks. We discuss this literature at the end of this section.} An open-ended survey with text boxes, on the other hand, often yields short and unclear responses. It also cannot follow up to clarify the points that respondents raise, which limits its value for collecting data on a topic as complex as the tasks that workers perform.

To address these challenges and learn about the reach of AI at work, we use what sociologists refer to as qualitative interviews: in-depth conversations in which an interviewer asks open-ended questions and follows up on the answers to learn about respondents' practices and views in their own words \citep{Weiss1994,SmallCalarco2022}. For our purpose, qualitative interviews have three advantages over traditional surveys. They are flexible enough to ask workers about their own key day-to-day tasks, instead of a list of tasks fixed in advance. Because the conversation proceeds step by step, respondents do not have to describe all their tasks at once, which leads to more complete and detailed answers. They allow workers to describe how they interact with AI in those tasks, and the interviewer can immediately follow up on unclear responses. And they do not require the researcher to know the reasons for using or not using AI before the data are collected. The drawback is that qualitative interviews are typically prohibitively expensive at scale, severely limiting coverage across the many occupations in the labor market.

To overcome this drawback, we conduct AI-led qualitative interviews at scale using the methodology of \citet{GeieckeJaravel2026}. This methodology is part of an active literature that studies large language models as interviewers \citep[see, e.g.,][]{ChopraHaaland2026,Cuevas2025,Guven2026,Wuttke2025}. In these interviews, an AI interviewer conducts the conversation that a human interviewer would conduct in a traditional qualitative interview. We only allow voice input for respondents. This is important for two reasons. Voice input elicits richer and more detailed answers than typing, and these details are the information we need to learn about key tasks and reasons. It also guards against automated survey responses by text bots. We interview 769 US workers recruited on Prolific in September and October 2026. As broad occupational coverage is essential for a study of tasks, we recruit across occupations in a way that aims to reflect the US workforce. Our sample includes workers from all 22 two-digit SOC major groups, and the 3-digit and 6-digit SOC occupations in the sample account for 96\% and 72\% of US employment, respectively.

The interviews have three parts, and the order and content of each part follow from what we want to measure. Each interview lasts 20 to 25 minutes. In the first part, the interviewer asks about the respondent's key tasks before it raises the topic of AI. This ensures that the key tasks on which our measures are based are those that come to workers' minds without priming about AI. The interviewer then uses these key tasks, together with the respondent's qualifications, to assign an O*NET-SOC occupation code interactively with the respondent, so that we can link key tasks to a standard classification of occupations. In the second part, the interviewer asks which of these key tasks the respondent uses AI for, and why. This includes a question on whether AI performs any key task entirely on its own, so that we can distinguish full automation from use together with the worker. In the third part, the interviewer asks why the respondent does not use AI for some key tasks.

We extract structured data from the interview transcripts in four steps. First, we take the key tasks that respondents name before the interviewer brings up AI and map them to the Detailed Work Activities (DWAs) of the O*NET taxonomy, which gives each respondent a list of standardized key tasks. Second, we assign AI use to each respondent--DWA pair. Third, we code whether AI performs any key task entirely on its own. Fourth, we code the reasons for using and for not using AI.

Given the number of transcripts, we use language models to extract the data. Such information extraction is difficult to replicate, however, when it relies on proprietary tools such as AI coding agents, which combine a language model with other software. Providers continually update these tools, and their exact workings are, by construction, not publicly known. We instead draw on recent advances in smaller local language models and develop a pipeline that relies entirely on an open-weight model to analyze the interviews. The model we use is available for download and can be run locally on a sufficiently powerful laptop or graphics processing unit (GPU). We also report the full prompts and settings of the model in Appendix~\ref{app:llm}. Because randomness is a feature of language models, we assess the reliability of the coding across repeated runs (see Appendix~\ref{app:reliability}).

This analysis allows us to uncover three key findings. Throughout, we weight respondents by the employment shares of their occupations in the US workforce.

\paragraph{1. AI use is widespread, but most workers currently use AI for only a small share of their key tasks.} More than half of US workers use AI for at most one tenth of their key tasks. At the extensive margin, 51\% of workers use AI for at least one key task. At the intensive margin, these AI users use it for only 27\% of their key tasks on average, and half of them for at most one fifth. Importantly, uncovering this requires task-level information for each worker, which our interviews provide. Both margins are highest in non-routine analytical occupations and lowest in routine manual ones.

\paragraph{2. AI mostly augments tasks and rarely automates them.}
When respondents who report AI use are asked explicitly whether AI handles any of their key tasks entirely on its own, only 3.5\% of them report such a task. Saving time or effort is the most common reason for using AI (65\% of AI users). However, 57\% of AI users also use it to improve the quality of their work, and 49\% use it to do something they could not otherwise do.

\paragraph{3. The reasons for doing tasks without AI are diverse.}
46\% of workers say that AI is not capable enough for some of their key tasks, and nearly all of them also name additional barriers, such as the physical nature of the work, the need for human interaction, or constraints on access, rules and data.\footnote{Workers name 3.2 reasons on average.} These barriers differ by type of work. In manual occupations, the leading reason is the physical nature of the work. Physical tasks are not confined to manual jobs, however, as 30\% of workers in cognitive occupations also mention them. In cognitive occupations, the reasons are more spread out and commonly include the need for human interaction, rules or employer policies that restrict the use of AI, and the lack of a net benefit from using AI.

\medskip
\noindent Taken together, these facts describe AI use that covers only a selection of workers' key tasks and mostly augments workers. The barriers to wider use are diverse, ranging from the physical and interpersonal nature of many tasks to constraints on access, rules and data.

Our paper contributes to the literature on how AI is used and how it affects work. Experimental and field studies show that AI raises productivity in specific tasks \citep{Noy2023,Brynjolfsson2025}, but they cover few tasks and occupations. Beyond these studies, three strands of work measure how AI relates to work. The first measures the exposure of tasks and occupations to AI \citep{Brynjolfsson2018,Webb2020,Felten2021,Eloundou2024}. Exposure measures capture the potential for AI use and not actual use. \citet{Bick2026} compare them with measured adoption and find that exposure scores explain at most about half of the variation across occupations and tasks, with clerical and administrative work showing much lower adoption than the scores predict, and \citet{Lindenlaub2026} find that exposure is only weakly related to reported AI use among German workers. The second strand draws on worker surveys to document how widely AI is adopted. These surveys record whether workers use AI in their jobs and how intensively they do so, and several also ask about its use for a selection of predefined tasks \citep{Bick2026b,Bick2026a,Lindenlaub2026,Humlum2025}. Because these tasks are chosen in advance, however, such surveys cannot capture the full range of key tasks that an individual worker performs. The third strand uses chat logs from AI platforms \citep{Handa2025,Chatterji2025,Tomlinson2025,Iscenko2026}. Chat logs are large in scale and show what users ask AI, but platform users are a selected group of workers \citep{YinOgut2026}. Chat logs also often do not record the user's occupation, so that chats are assigned to tasks without knowing the user's job and the link to occupations is indirect and noisy. Most importantly, they contain no information about non-users or about reasons for non-use. We add to these strands by measuring, for each worker, the key tasks they perform, the key tasks for which they use AI, how they use it, and why they do not use it for other tasks.

A related paper is \citet{Bick2026}, who measure AI adoption at the task level in a nationally representative and repeated online survey. Respondents indicate for which of the ten most important O*NET work activities of their occupation they regularly use generative AI, which shows how widespread AI use is among workers who perform the same task. Our interviews take a different angle. Workers describe all their key tasks in their own words, so we can measure how much of each worker's work AI covers, how it is used and why it is not used. This matters in practice, as about half of the activities that workers describe in our interviews fall outside the work activities that O*NET associates with their occupation.\footnote{Many common activities are not listed for a respondent's occupation because O*NET links each work activity to only a limited number of occupations. Entering information into databases or software, searching for information and coordinating with other workers, for instance, are each linked to fewer than 3\% of occupations.}

The remainder of this paper is organized as follows. Section~\ref{sec:method} describes the methodology, including the interviews, how we extract key tasks, AI use and reasons from the transcripts, and how we measure AI adoption. Section~\ref{sec:data} describes the sample and the extracted data. Section~\ref{sec:results} presents the results on the extent of AI adoption, on task automation, and on the reasons for AI use and AI non-use. Section~\ref{sec:conclusion} concludes.

\section{Methodology}\label{sec:method}

This section describes how we collect the interview data (see Section~\ref{sec:interviews}), how we extract tasks, AI use and reasons from the transcripts (see Section~\ref{sec:tasks}), and how we measure AI adoption (see Section~\ref{sec:measures}).

\subsection{The Interviews}\label{sec:interviews}

Understanding how AI changes work requires knowing which tasks make up a job, which of these tasks are done with AI, how AI is used for them, and why it is not used for the rest. We use the methodology of \citet{GeieckeJaravel2026} to conduct AI-led qualitative interviews with US workers on these questions. The full system prompt and model settings for these interviews are provided in Appendix~\ref{app:interviewspecs}, so that they can be used with the open-source interview platform. Each respondent has a conversation with an AI interviewer, who asks about the respondent's job, key tasks, use of AI and reasons for not using it, follows up on what the respondent says, and leaves a transcript in the respondent's own words. The methodology has been shown to be robust in comparisons with human expert interviewers and with respondent-based quality metrics. The interviewer follows established practices in sociology. For example, the prompt instructs the model to avoid leading questions, as well as ``why'' questions that respondents may perceive as judgmental, to follow up on answers in order to understand them in depth, and to ask regularly for examples. This leads to natural conversations between the interviewer and respondents. For full details, see \citet{GeieckeJaravel2026}.

\begin{figure}[tp]
\centering
\caption{The Start of an Interview}\label{fig:screenshot}
\includegraphics[width=0.75\textwidth]{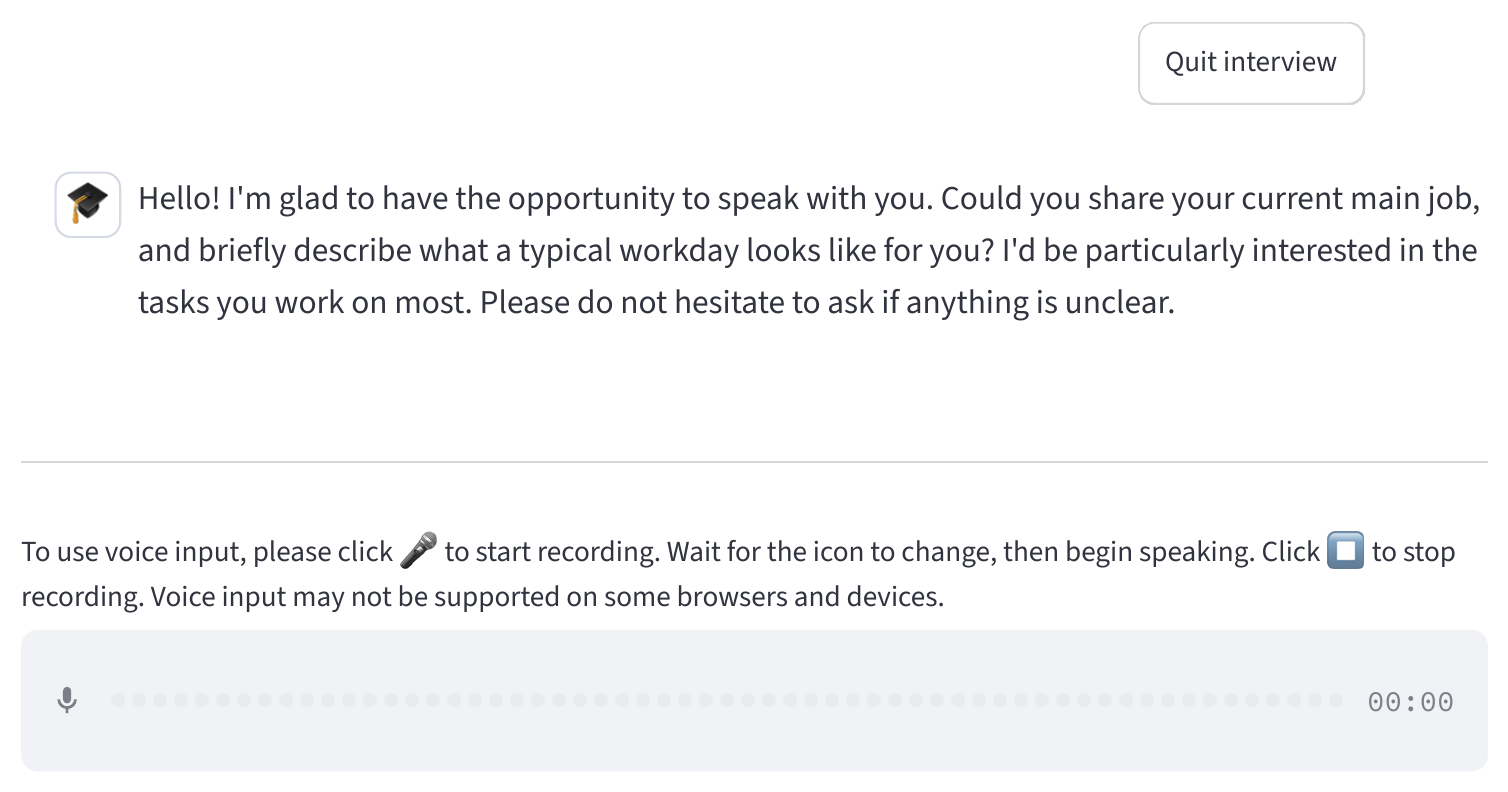}
\fignote{Screenshot of the interview interface at the start of an interview. The interviewer's first message is shown at the top, and respondents answer by voice with the recording control below it.}
\end{figure}

Our interviews run on Anthropic's Opus 5.5 model. While we use an open-weight local model for the analysis of the transcripts, we choose a frontier model for the interviews because the AI interviewer interacts directly with hundreds of respondents, and such models are currently the most extensively tested with human users and the most carefully aligned with ethical standards. We enforce voice input for all respondents, i.e., we do not accept typed answers. \citet{GeieckeJaravel2026} find that enforcing voice input improves the quality of interview responses, as judged by experts, since it tends to elicit more detail than typed answers. Equally important, it rules out bots as survey respondents on online platforms (other than the most advanced ones that can generate voice themselves). Audio answers are transcribed on the spot using the Whisper model by OpenAI, and respondents confirm each transcription before the interviewer continues. Figure~\ref{fig:screenshot} shows the start of an interview as respondents see it.

Each interview lasts 20--25 minutes and has three parts of roughly eight questions each, which we describe in more detail below. Part I covers the key tasks in the respondent's main job and ends with the interactive assignment of an O*NET-SOC code to that job based on these tasks and the respondent's qualifications. Part II covers AI use in the main job, and Part III covers the reasons for not using AI. The order is deliberate: respondents describe their key tasks before the interviewer raises the topic of AI, so the list of key tasks does not depend on the AI questions that follow. Respondents were told that the interview concerns their main job, excluding work on the online platform used for recruitment (see Section~\ref{sec:sample}), and the interviewer redirects respondents who drift to other topics, for example AI use outside their main job. The full interviewer prompt is reproduced in Appendix~\ref{app:interviewspecs}.

Respondents rate the interviews very well (see Figure~\ref{fig:feedback} in Appendix~\ref{app:figures}). Of the respondents in our sample, over 96\% state that the interview captured the key tasks in their job well or very well, and 90\% state the same for which tasks they do and do not use AI for. Only 16\% state that they would prefer a human interviewer if they repeated the study.\footnote{45\% are indifferent and 38\% would prefer an AI interviewer.}

\subsubsection{Part I: Key Tasks and Occupational Classification}

The first part of the interview establishes what a respondent does. Every interview opens with the message shown in Figure~\ref{fig:screenshot}:
\begin{quote}\small
\emph{Interviewer:} Hello! I'm glad to have the opportunity to speak with you. Could you share your current main job, and briefly describe what a typical workday looks like for you? I'd be particularly interested in the tasks you work on most. Please do not hesitate to ask if anything is unclear.
\end{quote}
Respondents usually start with their job title and a description of their workday, and the interviewer asks for clarification and detail until it understands the key tasks.

Towards the end of this part, the interviewer works with the respondent to assign an O*NET-SOC (2019) code to their main job, based on the key tasks the respondent has described and, where applicable, their qualifications. The procedure builds on methods for coding occupations during the interview, in which respondents choose among suggested codes \citep{Schierholz2018}. This allows respondents, who know their jobs best, to confirm or correct the code while ambiguities can still be resolved. The procedure has two steps. First, where appropriate, the interviewer asks about qualifications, which help to distinguish between otherwise similar occupations. It then lists the five most closely related codes from the official classification and suggests the one it considers the closest match, typically with a brief justification based on the respondent's key tasks. Second, the respondent accepts the suggestion, chooses another code from the list, or asks for further suggestions if none of the five fits. Most respondents accept the first suggestion. The interviewer has access to the full list of O*NET-SOC codes, so that it suggests only valid ones. We do not provide it with further detail, such as the O*NET task list of each occupation, to avoid prompting it to ask about key tasks that the respondent has not named.

Once the code is assigned, the respondent is asked whether all key tasks in the main job have been discussed thoroughly. Tasks discussed up to this point count as the Part-I key tasks in our analysis, and the interview then moves on to AI use.

\subsubsection{Part II: AI Adoption}\label{sec:part2}

The second part of the interview turns to AI. It always begins with:
\begin{quote}\small
\emph{Interviewer:} Many thanks for your answers so far! Next, I would like to move the focus to the use of artificial intelligence (AI). Could you share if you use AI to work on the key tasks in your main job?
\end{quote}
The question elicits AI use for the key tasks in the main job. In our analysis we count only the key tasks named in Part I, so that the list of key tasks does not depend on AI use (see Section~\ref{sec:tasks}).

If the respondent says they do not use AI for any key task, the interview moves to Part III. The interviewer does not probe a clear ``no'', to avoid leading questions and over-reporting of AI use, but vague answers such as ``Typically, I would not use AI'' would prompt a follow-up on whether AI is used occasionally. If the respondent uses AI, the interviewer asks how AI is used in their workflow, including what led them to start using it.

For respondents who use AI for the tasks in their work, the part ends with a question on end-to-end automation:
\begin{quote}\small
\emph{Interviewer:} To conclude this part of the interview, I'd like to make sure I understood precisely whether any tasks in your main job are now performed entirely by AI, rather than you working with AI or supervising it. Are there any key tasks you used to do in your main job that AI now handles entirely on its own, so that you no longer spend any time on them at all?
\end{quote}
The interviewer asks clarifying questions to ensure that any example is a task performed autonomously by AI and not a task where AI supports work that still requires human involvement.

\subsubsection{Part III: AI Non-Adoption}

The third part of the interview asks about the key tasks for which the respondent does not use AI. It begins with:
\begin{quote}\small
\emph{Interviewer:} Let's now turn to the key tasks in your main job where you do not use AI. Could you tell me more about the reasons you do not use AI for these tasks?
\end{quote}
The interviewer follows up to understand the reasons in the respondent's own words and the key tasks they refer to. Every respondent answers this part, including those who use AI for other key tasks. We therefore learn why AI is not used at the task level for every worker, and not only why some workers do not adopt it at all.

\subsection{Extraction of Tasks, AI Use and Reasons}\label{sec:tasks}

The interviews produce transcripts, but measuring adoption at the task level requires a dataset of key tasks that is comparable across respondents. We construct it in four steps. First, we map the key tasks that respondents name to the O*NET taxonomy of work activities. Second, we assign AI use to each of these tasks. Third, we identify whether AI automates any task in full. Fourth, we extract the reasons respondents give for using and for not using AI.

We use an open-weight reasoning language model, Google's Gemma 4 26B A4B in 8-bit precision, for each of the four steps. We choose an open-weight model to make replication feasible: its weights are public and do not change over time, so the model we use is available for download and can be run locally on a sufficiently powerful laptop or GPU (see Appendix~\ref{app:llm} for details). Coding what respondents say in their own words inevitably introduces measurement error, whether the coding is done by language models or by humans. To reduce this error as far as possible, we aim to design the instructions to the model (the prompts) to be clear and logically consistent, as well as easy for humans to read. For each interview, the model reads the transcript and, after reasoning, returns a table in comma-separated values (CSV) or JavaScript Object Notation (JSON) format. It supports each answer with an excerpt from the transcript. Because the model generates its answers by sampling, its output varies somewhat from run to run, even when the instructions are identical and the open-weight model is run locally. Information extraction tasks as complex as those in this study require a model which reasons endogenously over tokens (i.e., has a conversation with itself akin to a kind of scratch-pad) before responding with the final answer. Importantly, temperature (the parameter that controls the degree of this sampling randomness) should not be set to zero for such reasoning models, as they are typically designed to run at non-zero default values and may otherwise produce reasoning loops and nonsensical answers. To assess the variability of the coding on the main outcomes of the paper, Appendix~\ref{app:reliability} therefore reports how the results vary across ten runs. The results presented in this paper's main text use the first run. Appendix~\ref{app:llm} describes the model and its settings in detail and lists the full prompts used for the information extraction steps.

\paragraph{Step 1: Mapping key tasks to O*NET.} O*NET contains two granular sets of activities: about 19,000 tasks and 2,087 Detailed Work Activities (DWAs). O*NET links each occupation to a set of tasks and each task to one or more DWAs, so that each occupation is associated with a set of DWAs (20 on average). DWAs aggregate into 332 Intermediate Work Activities (IWAs), which aggregate into 41 Generalized Work Activities (GWAs). Following \citet{Bick2026}, we map self-reported activities to DWAs rather than to O*NET tasks, because DWAs are worded more intuitively and correspond more naturally to what respondents say. The mapping gives each respondent a list of standardized key tasks and lets us aggregate them by type and compare them across occupations.

We map only the key tasks that respondents name in Part I. When asked specifically about AI in Parts II and III, respondents who use it may name additional activities that had not come to mind earlier. Restricting the data to Part I removes this source of selection and ensures that we focus on key tasks. All our adoption measures therefore refer to AI use for the key tasks that respondents name before the interviewer brings up AI.

To construct the mapping between self-reported activities and DWAs, the model reads Part I of the transcript, lists the tasks that the respondent says they do in their main job, with a supporting excerpt, and assigns each of them to a DWA. We instruct the model to list only work that the respondent does themselves in their main job. We also instruct it to use the DWAs that O*NET associates with the respondent's occupation first, and another DWA only if none of them matches or another one is clearly better. This focuses the mapping on the core activities of an occupation, while activities without a match in the occupation's list can be matched to any DWA. A self-reported activity can map to more than one DWA. For example, ``Check out customers at the register'' maps to ``Operate cash registers'' and to ``Process sales or other transactions''. Conversely, more than one self-reported activity can map to the same DWA. For example, ``Supervise recess'' and ``Direct students to their seats in the cafeteria'' both map to ``Supervise school or student activities''. In what follows, we refer to the DWAs mapped to a respondent's activities as their key tasks, or simply as tasks.

\paragraph{Step 2: Assigning AI use.} The model then labels each self-reported activity from the first step as one the respondent uses AI for, one they do not use AI for, or one the transcript does not discuss. It reads the full transcript and the list of activities and supports every label with an excerpt, except for the label ``not discussed''. The goal is to focus only on AI use that the respondent reports for the activity in their main job, not general discussion unrelated to their work or to the activities extracted in Step 1.

\paragraph{Step 3: Full automation.} We code full automation of any task at the level of the respondent, from the question at the end of Part II (see Section~\ref{sec:part2}), which the interviewer asks respondents who use AI. For each of these respondents, the model reads the part of the transcript that starts with the question. It records if the respondent reports at least one task that they used to do but no longer touch at all because AI now handles it entirely on its own, with a supporting excerpt. We code this twice with the same instructions. Our main measure uses the respondent's answer to the question together with all of the interviewer's follow-up questions and the respondent's replies. For reference, we also code the first answer alone, which approximates what a single open-ended survey question would record. The follow-up questions matter here in particular because some respondents may first report that AI handles a task, but their answers to the follow-up questions show that they still intervene in or supervise the task to some degree, so that it is not fully automated. In very few cases, respondents who first name no example describe a fully automated task in response to the follow-up questions.

\paragraph{Step 4: Reasons.} We extract the reasons respondents give for using AI (Part II) and for not using AI (Part III) in two stages. Based on an initial reading of the transcripts, we group the reasons for using AI into five categories and the reasons for not using AI into eleven categories, each list with a residual category for other reasons. The model then reads each respondent's full transcript and decides, for each reason on the list, whether the respondent gives it, supporting each reason it records with an excerpt. It also records which reason the respondent gives first. Reasons are therefore recorded at the level of the respondent, as in Step~3, and not at the level of the task, and a respondent can give several reasons.

\subsection{Measures}\label{sec:measures}

Based on the steps above, we construct several measures. Step~1 yields a table in which each row links a self-reported activity to an O*NET DWA, so that an activity mapped to several DWAs appears in several rows. Our unit of observation is the task (DWA) of a respondent, so we count each DWA only once per respondent, even if several activities map to it. A respondent uses AI for a task if they use AI for at least one of the self-reported activities mapped to it, and activities that the transcript does not discuss count as no AI use. A respondent is counted as an \emph{AI user} if they use AI for at least one Part-I key task. The \emph{extensive margin} is the share of respondents who are AI users. The \emph{intensive margin} is the average, over only AI users, of the share of a user's own Part-I key tasks for which they use AI. Because the interviews cover all the key tasks a respondent names, we observe this share for every respondent. For the reasons extracted in Step~4, we report for each one the share of respondents who mention it and the share who give it first. We use the first reason a respondent gives as an approximation of their \emph{main reason}. A respondent's answer is counted as \emph{full automation} if the coding of the full-automation question finds a key task that AI now handles entirely on its own.

We report 95\% confidence intervals. These are Wilson intervals for shares of respondents, using the effective sample size for population-weighted shares (see Section~\ref{sec:sample}), and bootstrap intervals over AI users for the intensive margin.

\section{Data}\label{sec:data}

Our data come from the interviews and from a short survey that respondents complete afterwards. From the interview transcripts, we extract data on tasks, AI use and reasons, and construct our measures of AI adoption (see Sections~\ref{sec:tasks} and~\ref{sec:measures}). The survey collects demographics and job characteristics, including firm characteristics, working hours and earnings.

\subsection{Sample}\label{sec:sample}

We recruit US-based workers on Prolific, an online platform for research participants, in September and October 2026. We screen Prolific participants on their employment status and only include participants who work full-time or part-time outside Prolific. Participants complete the interview and then the survey, and they receive the code that gives access to the survey only after finishing the interview. This gives us a completed interview and survey for each respondent.

\begin{figure}[tp]
\centering
\caption{Occupation Shares in the Sample and in the US Workforce}\label{fig:sample}
\includegraphics[width=\textwidth]{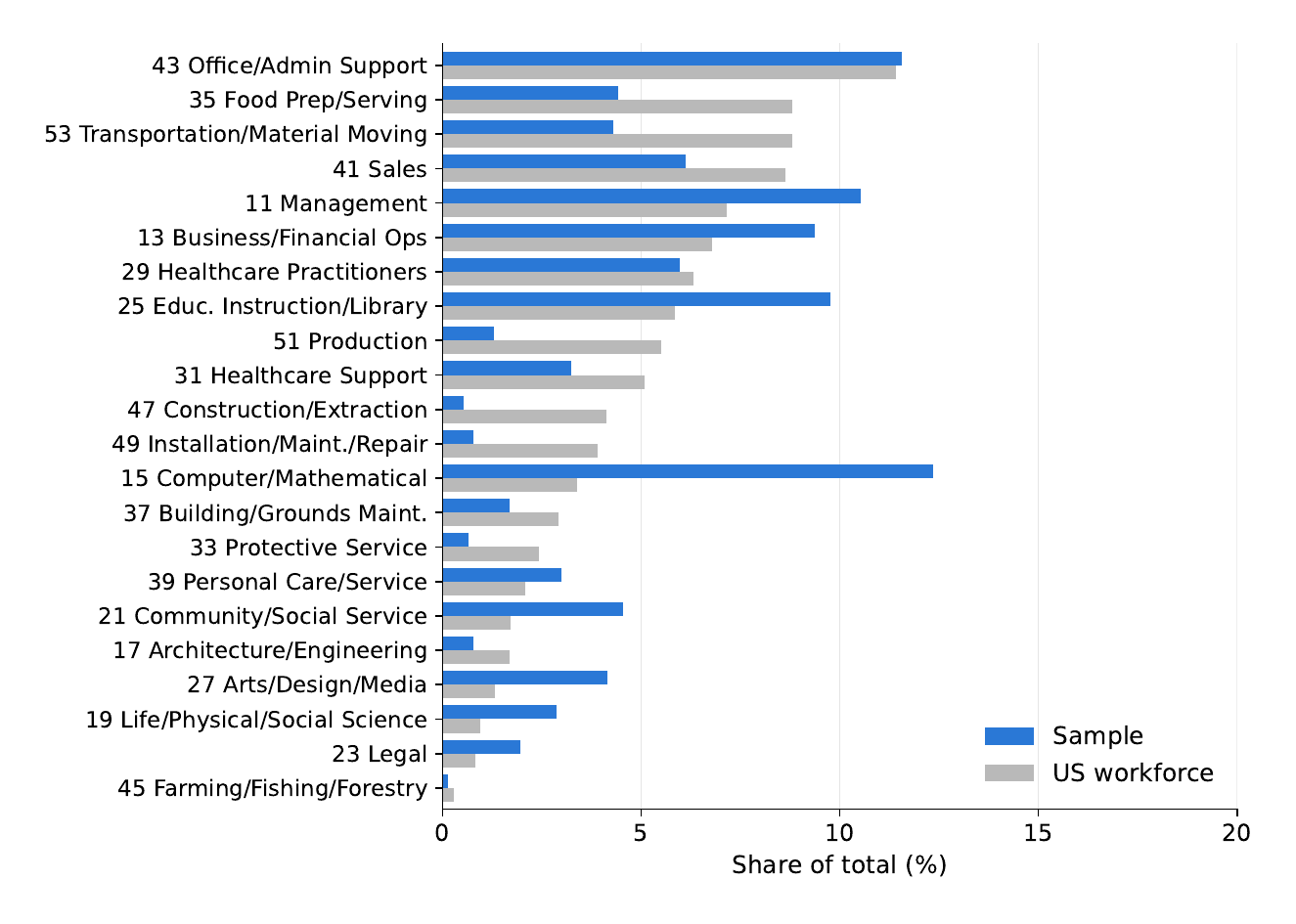}
\fignote{Sample ($n = 769$) and US workforce shares by 2-digit SOC major group. Workforce shares: BLS OEWS 2025.}
\end{figure}

We exclude two small groups. About 1\% of completed responses showed limited engagement with the interview questions (in some cases the respondent ended the interview early), or have voice transcriptions that are illegible or in a foreign language. Another 1\% described their work on Prolific as their main job, although they were screened on holding another job and were asked about their other main job in the interview. Our final sample contains 769 US workers.

The main concern with recruiting on an online platform is selection into a narrow set of occupations. We therefore use the information available on Prolific to recruit respondents from as broad a range of occupations as possible, aiming for relative shares that reflect the US workforce. Our final sample includes respondents from all 22 two-digit SOC major groups and covers 6-digit SOC codes representing 72\% and 3-digit SOC codes representing 96\% of US employment.\footnote{Source: Occupational Employment and Wage Statistics (OEWS) of the US Bureau of Labor Statistics (BLS), May 2025. We also use these employment figures for the weights below.} Figure~\ref{fig:sample} compares the occupational distribution of the sample with that of the US workforce. With the exception of computer and mathematical occupations, which are over-represented, the sample shares of all occupation groups are within 5 percentage points of their shares in the US workforce. To account for these differences, we report population-weighted results for the workforce as a whole and for all occupation groups broader than the 2-digit level. The weights are the employment share of the respondent's 2-digit occupation group in the US workforce divided by the number of respondents in our sample in that group.

Table~\ref{tab:main_study_summary_stats} compares the demographic characteristics of the sample with those of the US employed population. Because our main goal was broad occupational coverage, we prioritized it over matching the US workforce on age, sex and ethnicity. Reassuringly, once we control for occupation and for proxies of finer occupational detail, the demographic characteristics we observe do not significantly predict adoption (see Section~\ref{sec:extent}), which suggests that these demographic differences have little effect on our estimates of adoption.

\begin{table}[htbp]
\centering
\caption{Main Study Sample vs.\ US Employed Population}
\label{tab:main_study_summary_stats}
\begin{tabular}{p{\dimexpr\linewidth-15em\relax} S[table-format=2.1] S[table-format=2.1]}
\toprule
Statistic & {\begin{tabular}[b]{@{}c@{}}Our Sample\\($n=769$)\end{tabular}} & {\begin{tabular}[b]{@{}c@{}}US Employed\\Population\end{tabular}} \\
\midrule
\multicolumn{3}{l}{\textbf{Gender}} \\
\quad \% Female & 60.2 & 47.1 \\
\quad \% Male & 39.1 & 52.9 \\
\quad \% Other / not listed & 0.7 & {---} \\
\addlinespace
\multicolumn{3}{l}{\textbf{Work Status}} \\
\quad \% Employed full-time & 70.7 & 82.5 \\
\quad \% Employed part-time & 29.3 & 17.5 \\
\quad \% Self-employed & 9.4 & 10.3 \\
\addlinespace
\multicolumn{3}{l}{\textbf{Age}} \\
\quad Age 16--19 & 0.9 & 3.4 \\
\quad Age 20--24 & 8.3 & 8.8 \\
\quad Age 25--34 & 33.7 & 22.2 \\
\quad Age 35--44 & 29.6 & 22.7 \\
\quad Age 45--54 & 17.4 & 19.8 \\
\quad Age 55--64 & 8.1 & 16.3 \\
\quad Age 65+ & 2.0 & 7.0 \\
\addlinespace
\multicolumn{3}{l}{\textbf{Ethnicity} (any mention; multi-select)} \\
\quad \% White or Caucasian & 70.9 & 75.7 \\
\quad \% Black or African American & 16.9 & 12.7 \\
\quad \% Asian & 6.8 & 7.5 \\
\quad \% Hispanic or Latino (any race) & 11.6 & 20.0 \\
\quad \% American Indian or Alaska Native & 1.7 & {---} \\
\quad \% Middle Eastern or North African & 1.4 & {---} \\
\quad \% Native Hawaiian or Pacific Islander & 0.1 & {---} \\
\quad \% Other & 0.7 & {---} \\
\addlinespace
\multicolumn{3}{l}{\textbf{Education}} \\
\quad Less than high school & 0.3 & 5.9 \\
\quad High school diploma, no college & 6.5 & 24.3 \\
\quad Some college, no degree & 17.3 & 13.2 \\
\quad Associate's degree & 10.4 & 11.2 \\
\quad Bachelor's degree only & 44.2 & 27.6 \\
\quad Advanced degree (Master's/Professional/Doctoral) & 21.3 & 17.8 \\
\bottomrule
\end{tabular}

\medskip
\begin{minipage}{\linewidth}
\footnotesize\raggedright
\textit{Notes:} All figures in percent. Sample: respondents with a completed survey and an interview with an assigned occupation code ($n=769$). Ethnicity allows multiple selections. Self-employed are classified as full- or part-time by weekly hours (under 40 hours: part-time). Dashes: no comparable benchmark. US benchmarks are 2025 annual averages for employed people (the October 2025 data were not collected because of the federal shutdown, so they are 11-month averages). The education benchmark covers people aged 25 and over. The self-employed benchmark is the total of incorporated and unincorporated self-employed workers.

\smallskip
\textit{Sources (US employed population):} BLS Current Population Survey, annual averages 2025, Tables cpsaat08 (gender, full-/part-time status, race and Hispanic or Latino ethnicity), cpsaat15 (age) and cpsaat07 (education), and BLS CPS Table A-9, annual averages 2025 (self-employed, incorporated and unincorporated).
\end{minipage}
\end{table}

\subsection{Extracted Tasks}\label{sec:extracted}

\begin{figure}[tp]
\centering
\caption{Reported Key Tasks (O*NET DWAs) per Interview}\label{fig:dwas}
\includegraphics[width=0.7\textwidth]{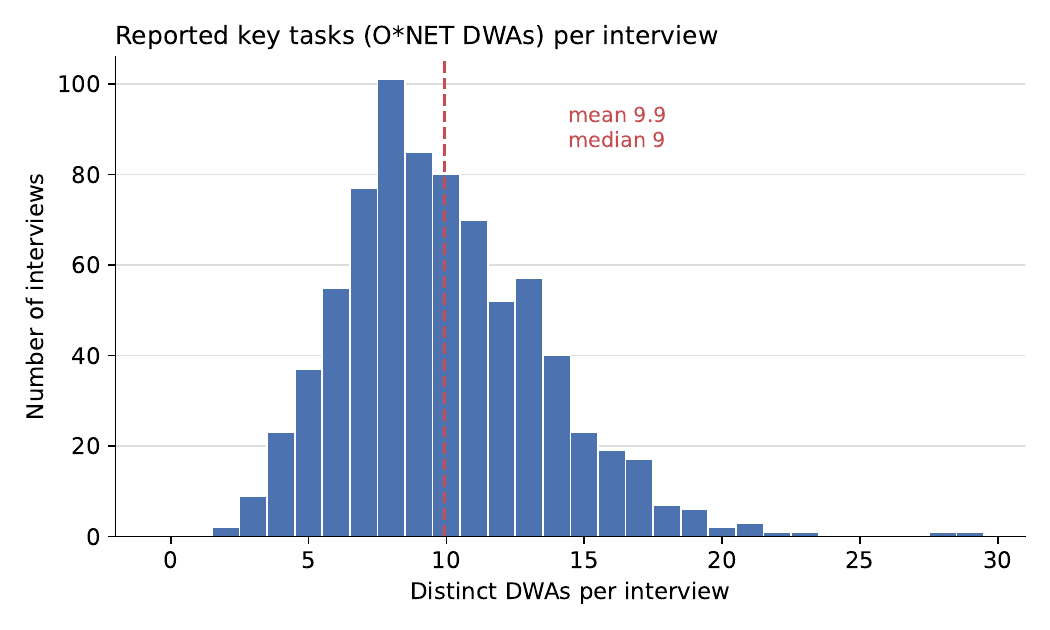}
\fignote{Number of distinct key tasks per respondent, based on activities reported in Part~I (main sample, $n = 769$). Dashed line: mean (9.9).}
\end{figure}

We apply the extraction described in Section~\ref{sec:tasks} to the 769 interviews. This maps the respondents' self-reported activities to 1,222 distinct key tasks (O*NET DWAs) and yields 7,628 respondent--task pairs, or 9.9 tasks per respondent on average. Figure~\ref{fig:dwas} shows the distribution of the number of key tasks per respondent.

We map over 94\% of the self-reported activities in our sample to a DWA.\footnote{There are two reasons why we do not map an activity. In most cases, the model finds no suitable DWA for it. In the remaining cases, the model chooses a DWA but changes the wording of its title slightly, so that the title is not in the O*NET list. We exclude these activities instead of assigning them to the closest title by fuzzy matching, which could result in incorrect matches (see Appendix~\ref{app:llm}).} Of the activities that we map to a DWA, about half fall outside the DWAs that O*NET associates with the respondent's occupation, even though we instruct the model to consider these first.\footnote{As noted in the introduction, O*NET links each work activity to only a limited number of occupations, so many common activities are not listed for a respondent's occupation. For 68 respondents, the occupation code has no DWA list in O*NET, mostly because it is an ``All Other'' code, and all their activities count as falling outside it.} A preset list based on a worker's occupation would therefore miss a large part of what workers report doing, which shows the value of letting respondents describe their key tasks in their own words.

\section{Results}\label{sec:results}

We document three key findings, with all numbers in this summary weighted to reflect the US workforce. First, AI use is widespread, but most workers currently use AI for only a small share of their key tasks. More than half of US workers use AI for at most one tenth of their key tasks. At the extensive margin, 51\% of workers use AI for at least one of their key tasks. At the intensive margin, these AI users use it for only 27\% of their key tasks on average, and half of them for at most one fifth. Second, AI mostly augments tasks and rarely automates them. When asked about end-to-end automation, only 3.5\% of respondents who use AI report a key task that AI now handles entirely on its own. Saving time or effort is the most common reason for using AI (65\% of AI users), but 57\% of AI users also use it to improve the quality of their work, and 49\% use it to do something they could not otherwise do. Third, the reasons for not using AI are diverse. 46\% of workers say that AI is not capable enough for some of their key tasks, and nearly all of them also name additional barriers, such as the physical nature of the work, the need for human interaction, or constraints on access, rules and data. These barriers differ by type of work. The physical nature of the work is the leading reason in manual occupations, but 30\% of workers in cognitive occupations also mention it. In cognitive occupations, the reasons are more spread out. Sections~\ref{sec:extent} to~\ref{sec:nonuse} document these findings. All measures are defined on Part-I key tasks (see Section~\ref{sec:tasks}).

\subsection{The Extent of AI Adoption}\label{sec:extent}

We start by reporting findings on the extensive margin of AI use. Weighting respondents by the employment share of their occupation (see Section~\ref{sec:sample}), 51\% of workers use AI for at least one key task.\footnote{Without weights, 59\% of respondents use AI for at least one key task. The unweighted rate is higher because occupations with high adoption, such as computer and mathematical occupations, are over-represented in our sample, while occupations with low adoption, such as food preparation and serving and transportation, are under-represented.} For comparison, \citet{Bick2026} report that 45\% of US workers aged 18--64 used generative AI for their job in May 2026 in a nationally representative survey. The two numbers are of similar magnitude, although they are not directly comparable, as our data were collected a few months later and we count only AI use for key tasks. Surveys that ask about a preset list of tasks for each occupation could miss a substantial part of this adoption. If we count AI use only for the DWAs that O*NET associates with the respondent's occupation, the extensive margin falls from 51\% to 37\%, and 28\% of AI users would not be counted as users.\footnote{All shares are population-weighted. The calculation covers the 701 respondents whose occupation has a DWA list in O*NET.}

\begin{figure}[tp]
\centering
\caption{Any AI Adoption across Occupations}\label{fig:ext_two}
\includegraphics[width=0.82\textwidth]{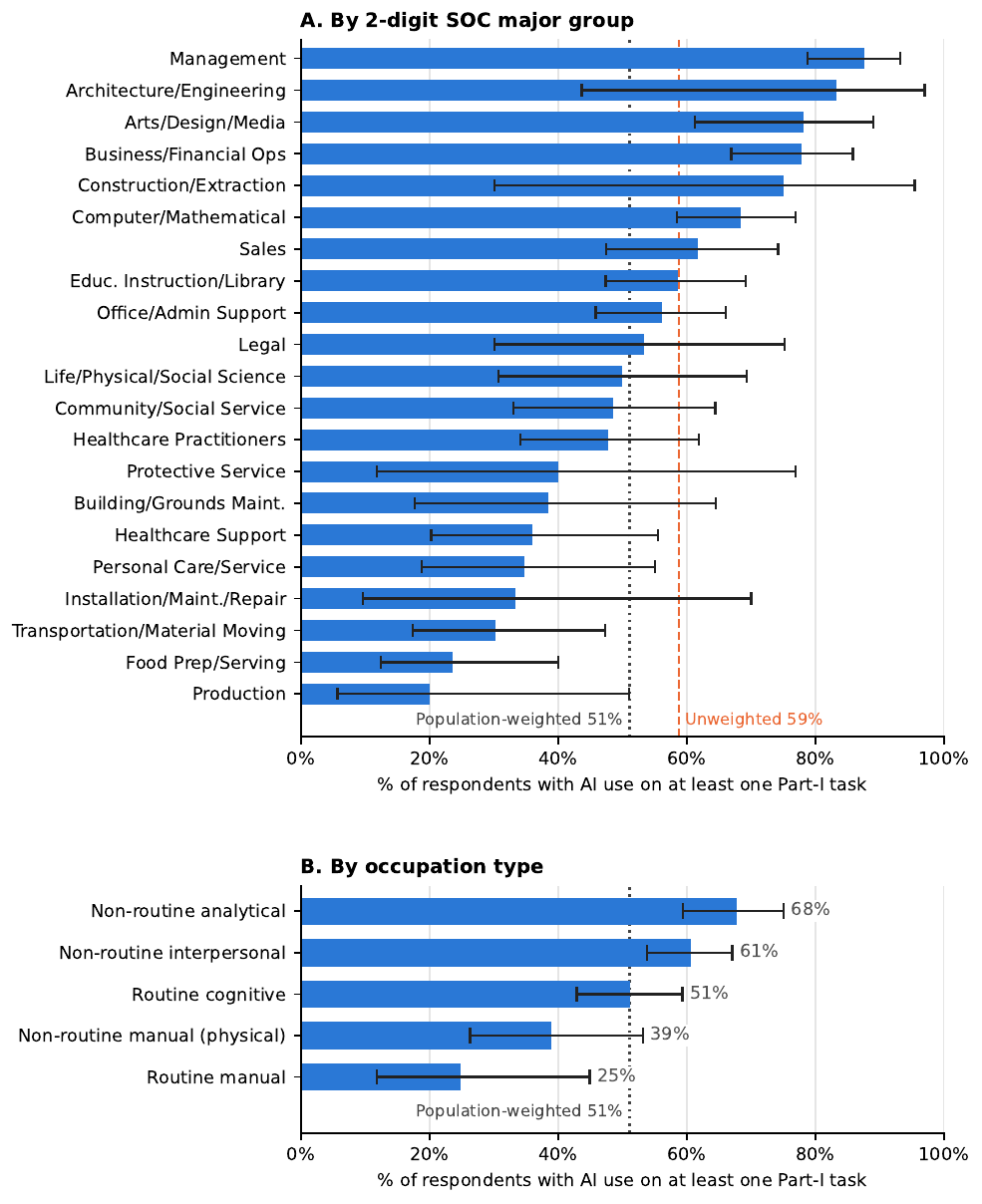}
\fignote{Share of respondents with AI use on at least one Part-I task. Panel A: 2-digit SOC major groups (farming, fishing and forestry, one interview, is not shown). Panel B: occupation types, defined as the highest of five O*NET task composites (Autor et al. dimensions), with population-weighted shares. Whiskers: 95\% Wilson confidence intervals, in panel B with the effective sample size. Dashed line (panel A only): unweighted average. Dotted line: average weighted using 2-digit occupation weights (BLS OEWS employment shares, May 2025). Base: all respondents ($n = 769$).}
\end{figure}

Adoption differs strongly across occupations. Panel A of Figure~\ref{fig:ext_two} reports adoption across 2-digit SOC occupations. Adoption exceeds 75\% in management, arts, design and media, and business and financial operations, and it is around 30\% or less in transportation and material moving, and food preparation and serving.

Table~\ref{tab:ai_use_regression_lpm_part1_fluid} reports linear probability models of respondent-level adoption, in which columns (1) to (5) progressively add demographics, job characteristics, industry fixed effects, 3-digit SOC fixed effects, and income and days working from home. We add income and days working from home because we expect them to proxy for more granular occupational differences within 3-digit SOC codes. We observe this information but cannot include fixed effects for narrower occupations given our sample size. Without occupation controls, women are less likely to use AI than men, and adoption rises with education (column 1). These associations weaken as we compare workers within narrower occupations. Once we control for occupation, or for proxies of finer occupational detail, we do not find significant differences in AI adoption across the main demographic groups.

\begin{table}[tp]
\centering
\caption{Correlates of any AI use on Part-I tasks: linear probability models}\label{tab:ai_use_regression_lpm_part1_fluid}
\begingroup
\setlength{\tabcolsep}{4pt}
\footnotesize
\renewcommand{\arraystretch}{0.9}
\begin{tabular}{>{\footnotesize\raggedright\arraybackslash}p{0.28\linewidth}*{5}{>{\footnotesize\centering\arraybackslash}p{\dimexpr(0.72\linewidth-12\tabcolsep)/5\relax}}}
\toprule
 & {\fontsize{8}{9.6}\selectfont(1)} & {\fontsize{8}{9.6}\selectfont(2)} & {\fontsize{8}{9.6}\selectfont(3)} & {\fontsize{8}{9.6}\selectfont(4)} & {\fontsize{8}{9.6}\selectfont(5)} \\
 & {\fontsize{8}{9.6}\selectfont\textit{Demo\-graphics}} & {\fontsize{8}{9.6}\selectfont\textit{+ Job charac\-teristics}} & {\fontsize{8}{9.6}\selectfont\textit{+ Industry FE}} & {\fontsize{8}{9.6}\selectfont\textit{+ 3-digit SOC FE}} & {\fontsize{8}{9.6}\selectfont\textit{+ Income, days WFH}} \\
\midrule
\quad Female & -0.095$^{***}$ & -0.069$^{*}$ & -0.048 & -0.011 & -0.006 \\*
 & {\footnotesize (0.036)} & {\footnotesize (0.036)} & {\footnotesize (0.037)} & {\footnotesize (0.040)} & {\footnotesize (0.040)} \\
\quad Age & 0.022$^{**}$ & 0.010 & 0.010 & 0.014 & 0.014 \\*
 & {\footnotesize (0.010)} & {\footnotesize (0.010)} & {\footnotesize (0.010)} & {\footnotesize (0.011)} & {\footnotesize (0.011)} \\
\quad Black & -0.036 & -0.054 & -0.066 & -0.063 & -0.066 \\*
 & {\footnotesize (0.048)} & {\footnotesize (0.048)} & {\footnotesize (0.048)} & {\footnotesize (0.051)} & {\footnotesize (0.051)} \\
\quad Hispanic or Latino & 0.062 & 0.064 & 0.043 & 0.067 & 0.065 \\*
 & {\footnotesize (0.055)} & {\footnotesize (0.055)} & {\footnotesize (0.055)} & {\footnotesize (0.058)} & {\footnotesize (0.058)} \\
\quad Asian & -0.087 & -0.073 & -0.080 & -0.058 & -0.050 \\*
 & {\footnotesize (0.076)} & {\footnotesize (0.077)} & {\footnotesize (0.077)} & {\footnotesize (0.074)} & {\footnotesize (0.073)} \\
\addlinespace[0.3em]
\multicolumn{6}{l}{{\small\textit{Education (ref.: HS or less)}}} \\*[1pt]
\quad Some college & 0.119 & 0.124 & 0.123 & 0.089 & 0.075 \\*
 & {\footnotesize (0.081)} & {\footnotesize (0.084)} & {\footnotesize (0.084)} & {\footnotesize (0.092)} & {\footnotesize (0.093)} \\
\quad Bachelor's & 0.213$^{***}$ & 0.182$^{**}$ & 0.152$^{*}$ & 0.064 & 0.041 \\*
 & {\footnotesize (0.074)} & {\footnotesize (0.077)} & {\footnotesize (0.078)} & {\footnotesize (0.086)} & {\footnotesize (0.088)} \\
\quad Advanced degree & 0.259$^{***}$ & 0.247$^{***}$ & 0.249$^{***}$ & 0.156 & 0.114 \\*
 & {\footnotesize (0.080)} & {\footnotesize (0.082)} & {\footnotesize (0.085)} & {\footnotesize (0.096)} & {\footnotesize (0.100)} \\
\addlinespace[0.3em]
\multicolumn{6}{l}{{\small\textit{Marital status (ref.: never married)}}} \\*[1pt]
\quad Married & 0.075$^{*}$ & 0.071 & 0.063 & 0.006 & 0.001 \\*
 & {\footnotesize (0.045)} & {\footnotesize (0.045)} & {\footnotesize (0.045)} & {\footnotesize (0.047)} & {\footnotesize (0.047)} \\
\quad Divorced/\allowbreak{}widowed & 0.038 & 0.055 & 0.052 & 0.061 & 0.058 \\*
 & {\footnotesize (0.060)} & {\footnotesize (0.059)} & {\footnotesize (0.060)} & {\footnotesize (0.061)} & {\footnotesize (0.061)} \\
\addlinespace[0.15em]
\quad Self-employed &  & 0.039 & -0.001 & -0.027 & -0.038 \\*
 &  & {\footnotesize (0.070)} & {\footnotesize (0.073)} & {\footnotesize (0.077)} & {\footnotesize (0.078)} \\
\quad Weekly hours (per 10 h) &  & 0.046$^{***}$ & 0.046$^{***}$ & 0.045$^{***}$ & 0.024 \\*
 &  & {\footnotesize (0.015)} & {\footnotesize (0.015)} & {\footnotesize (0.016)} & {\footnotesize (0.019)} \\
\addlinespace[0.3em]
\multicolumn{6}{l}{{\small\textit{Firm size, employees (ref.: 1--9)}}} \\*[1pt]
\quad 10--49 &  & -0.109 & -0.105 & -0.084 & -0.089 \\*
 &  & {\footnotesize (0.072)} & {\footnotesize (0.075)} & {\footnotesize (0.082)} & {\footnotesize (0.082)} \\
\quad 50--249 &  & -0.109 & -0.096 & -0.109 & -0.095 \\*
 &  & {\footnotesize (0.066)} & {\footnotesize (0.070)} & {\footnotesize (0.078)} & {\footnotesize (0.079)} \\
\quad 250--999 &  & -0.059 & -0.065 & -0.074 & -0.078 \\*
 &  & {\footnotesize (0.071)} & {\footnotesize (0.074)} & {\footnotesize (0.083)} & {\footnotesize (0.084)} \\
\quad 1,000--9,999 &  & -0.048 & -0.040 & -0.031 & -0.040 \\*
 &  & {\footnotesize (0.067)} & {\footnotesize (0.071)} & {\footnotesize (0.080)} & {\footnotesize (0.079)} \\
\quad 10,000+ &  & -0.117$^{*}$ & -0.104 & -0.100 & -0.105 \\*
 &  & {\footnotesize (0.067)} & {\footnotesize (0.070)} & {\footnotesize (0.080)} & {\footnotesize (0.081)} \\
\quad Don't know &  & -0.278$^{***}$ & -0.261$^{***}$ & -0.285$^{***}$ & -0.256$^{***}$ \\*
 &  & {\footnotesize (0.089)} & {\footnotesize (0.093)} & {\footnotesize (0.099)} & {\footnotesize (0.099)} \\
\addlinespace[0.15em]
\quad Log annual income &  &  &  &  & 0.073$^{**}$ \\*
 &  &  &  &  & {\footnotesize (0.035)} \\
\quad Days working from home &  &  &  &  & 0.021$^{*}$ \\*
 &  &  &  &  & {\footnotesize (0.011)} \\
\midrule
Observations & 769 & 769 & 769 & 769 & 769 \\
R-squared & 0.082 & 0.131 & 0.172 & 0.298 & 0.307 \\
Industry fixed effects & No & No & Yes & Yes & Yes \\
SOC fixed effects & No & No & No & 3-digit & 3-digit \\
\bottomrule
\end{tabular}
\endgroup
\par\vspace{3pt}
\begin{minipage}{\textwidth}
\footnotesize \textit{Notes:} OLS regressions. The dependent variable equals 1 if the respondent uses AI for at least one Part-I task. Robust standard errors in parentheses. Column (2) adds self-employment, weekly hours, tenure and firm size, column (3) industry fixed effects, column (4) 3-digit SOC fixed effects, and column (5) log annual income and days working from home. Ethnicity dummies are not mutually exclusive (omitted: White) and the omitted gender is male. Weekly hours and income are bracket midpoints, and tenure enters as bracket fixed effects. Not reported: other gender, age squared, other ethnicity, associate's degree, number of children, born in the US and tenure. $^{*}p<0.10$, $^{**}p<0.05$, $^{***}p<0.01$.
\end{minipage}
\end{table}

The occupational pattern suggests that adoption depends on what workers do. We make this explicit by classifying occupations along the five task dimensions of \citet{AcemogluAutor2011}, building on \citet{Autor2003}: non-routine analytical (e.g., software developers and market research analysts), non-routine interpersonal (e.g., managers, teachers and nurses), routine cognitive (e.g., customer service representatives and paralegals), routine manual (e.g., fast food workers and housekeeping cleaners), and non-routine manual or physical (e.g., stockers and order fillers, waiters and light truck drivers).\footnote{Appendix~\ref{app:autor} describes the classification in detail. We standardize 16 O*NET work-activity, work-context and ability items across O*NET-SOC occupations, average them into five composite measures, standardize the composites, and assign each occupation to the dimension with its highest composite. Occupations without O*NET ratings take the average score of related occupations in the same 6-digit SOC group, or else the same broad or minor group. The sample contains 209 non-routine analytical, 281 non-routine interpersonal, 174 routine cognitive, 35 routine manual and 70 non-routine manual (physical) respondents.} Using this classification, adoption is highly heterogeneous (panel B of Figure~\ref{fig:ext_two}). While 68\% of workers in non-routine analytical occupations use AI for at least one key task, the same figure amounts to only 25\% in routine manual occupations. Adoption is also high in non-routine interpersonal occupations, at 61\%, and lies in between in routine cognitive and non-routine manual occupations, at 51\% and 39\%.

\begin{figure}[tp]
\centering
\caption{Distribution of the Share of Key Tasks with AI Use among AI Users}\label{fig:int_dist}
\includegraphics[width=0.8\textwidth]{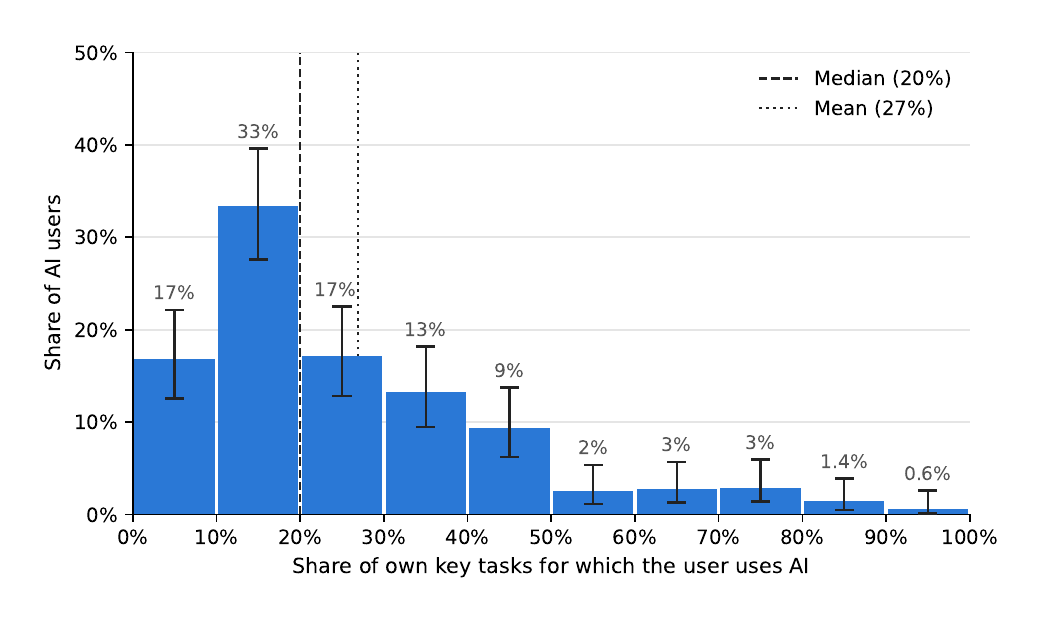}
\fignote{AI users by the share of their own Part-I key tasks for which they use AI, in bins of 10 percentage points; each bin includes its upper limit. Dashed line: median (20\%). Dotted line: mean (27\%). Shares are population-weighted using 2-digit occupation weights (BLS OEWS employment shares, May 2025). Whiskers: 95\% Wilson confidence intervals with the effective sample size. Base: AI users ($n = 452$).}
\end{figure}

We next turn to intensive margin adoption. Our design is particularly well suited to measuring this, as respondents describe all their key tasks. On average, AI users use AI for only 27\% of their key tasks.\footnote{\citet{Bick2026} also find adoption to be shallow. Their measure, however, is the share of workers who use AI for a given task.} Figure~\ref{fig:int_dist} shows how this share is distributed across AI users. Half of them use AI for at most a fifth of their key tasks, and only one in ten uses it for more than half. The finding that adoption is shallow is robust to the granularity of the task classification, as aggregating DWAs to IWAs or GWAs raises the intensive margin only modestly (see Table~\ref{tab:granularity} in Appendix~\ref{app:tables}). Combining the extensive and intensive margins, 57\% of US workers use AI for at most one tenth of their key tasks. On average, AI is used for 14\% of a worker's key tasks, 17\% in cognitive occupations and 7\% in manual occupations. Across all workers, AI therefore reaches only a small part of the key tasks they perform.

\begin{figure}[tp]
\centering
\caption{Share of Key Tasks with AI Use among AI Users across Occupations}\label{fig:int_two}
\includegraphics[width=0.82\textwidth]{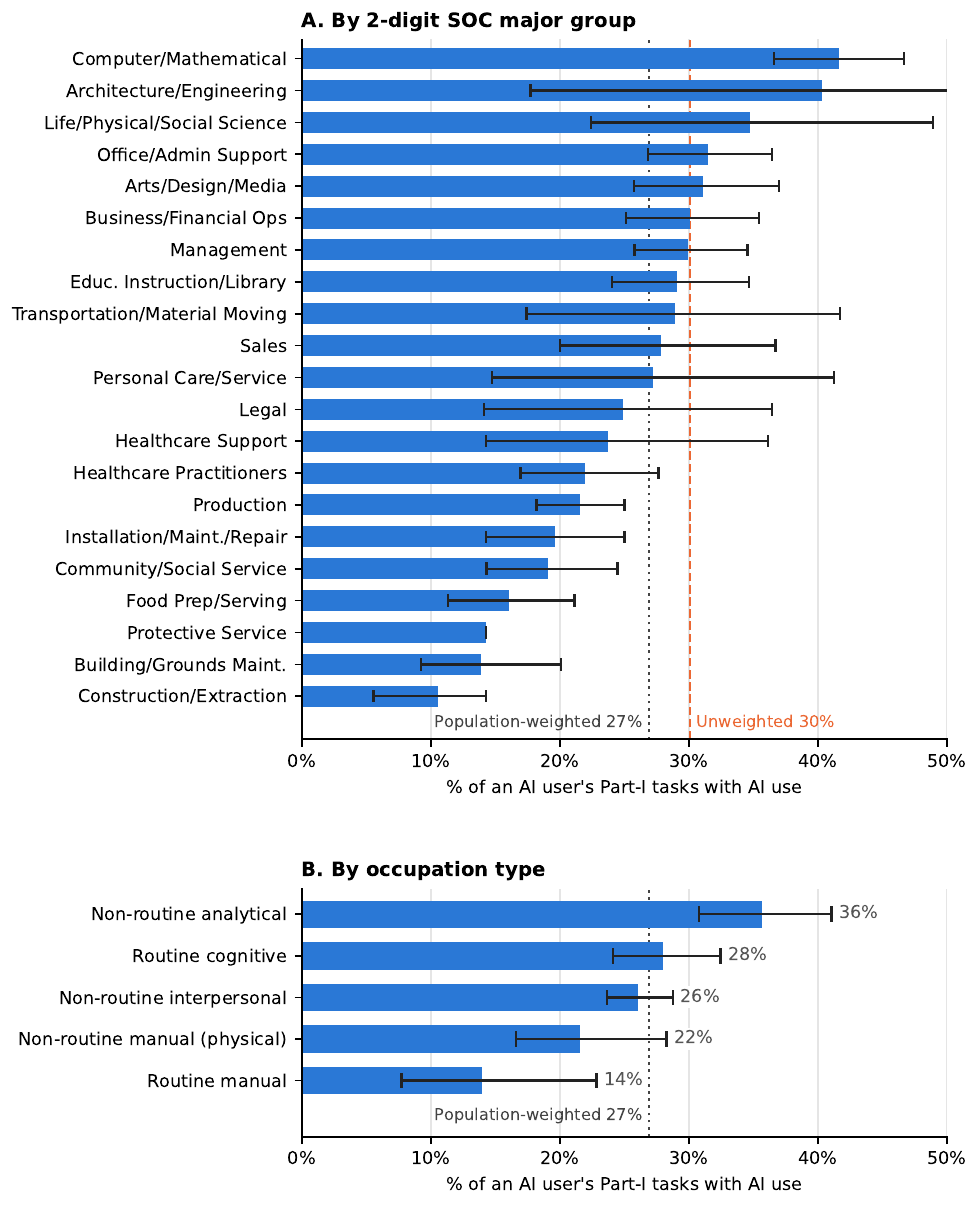}
\fignote{Average over AI users of the share of their own Part-I tasks with AI use. Panels, occupation types, weighting and lines as in Figure~\ref{fig:ext_two}. Whiskers: 95\% bootstrap confidence intervals over AI users. Some occupation groups have few AI users, so their intervals should be interpreted with caution. Base: AI users ($n = 452$).}
\end{figure}

The two margins also vary differently across occupations (see panel A of Figures~\ref{fig:ext_two} and~\ref{fig:int_two}). The extensive margin ranges from 20\% to 88\% across 2-digit SOC groups, whereas the intensive margin ranges only from 11\% to 42\% and is highest in computer and mathematical occupations. Occupation groups in which more workers use AI also tend to have users who apply it to more of their key tasks, but the relationship is moderate (Pearson correlation of 0.48, see Figure~\ref{fig:ext_int} in Appendix~\ref{app:figures}).

In line with the extensive margin, the intensive margin is highest in non-routine analytical occupations, where AI users use AI for 36\% of their key tasks, and lowest in routine manual occupations, at 14\% (see panel B of Figure~\ref{fig:int_two}). Non-routine interpersonal occupations rank second on the extensive margin, but AI users in these occupations apply it to only 26\% of their key tasks, around the same as in routine cognitive occupations, at 28\%.

Table~\ref{tab:top_bottom_dwa} lists the key tasks with the highest and lowest shares of respondents using AI, among key tasks performed by at least 15 respondents.\footnote{As individual key tasks are performed by relatively few respondents, these shares should be read as indicative.} At the top are developing software or computer applications (80\%) and developing instructional materials (77\%). The other key tasks in the top ten, with shares between 40\% and 52\%, include communicating with customers and stakeholders, analyzing data, promoting products or services, providing technical support and teaching-related tasks. At the bottom, 15\% of the ranked key tasks have no AI use at all. They include manual and service tasks such as cleaning facilities, delivering items and taking customer orders, tasks in schools such as supervising students, and administrative tasks such as processing customer bills or payments. The ranking thus mirrors the occupational pattern, with AI use highest for analytical and creative tasks and lowest for manual and service tasks.

\begin{table}[t!]
\centering
\small
\caption{O*NET Detailed Work Activities (DWAs) with the highest and lowest AI use}
\label{tab:top_bottom_dwa}
\begin{tabular}{p{0.56\textwidth}rrr}
\toprule
DWA & \begin{tabular}[b]{@{}r@{}}Respondents\\performing\end{tabular} & \begin{tabular}[b]{@{}r@{}}Using AI\\for it\end{tabular} & Share \\
\midrule
\multicolumn{4}{l}{\textit{Highest AI use}} \\
Develop software or computer applications & 20 & 16 & 80\% \\
Develop instructional materials & 22 & 17 & 77\% \\
Communicate organizational information to customers or other stakeholders & 21 & 11 & 52\% \\
Analyze data to identify trends or relationships among variables & 17 & 8 & 47\% \\
Contact current or potential customers to promote products or services & 16 & 7 & 44\% \\
Provide technical support for software maintenance or use & 19 & 8 & 42\% \\
Plan educational activities & 36 & 15 & 42\% \\
Monitor computer system performance to ensure proper operation & 20 & 8 & 40\% \\
Implement advertising or marketing initiatives & 20 & 8 & 40\% \\
Modify teaching methods or materials to accommodate student needs & 20 & 8 & 40\% \\
\addlinespace
\multicolumn{4}{l}{\textit{Lowest AI use}} \\
Process customer bills or payments & 31 & 0 & 0\% \\
Clean facilities or work areas & 24 & 0 & 0\% \\
Supervise school or student activities & 23 & 0 & 0\% \\
Deliver items & 23 & 0 & 0\% \\
Monitor student behavior, social development, or health & 22 & 0 & 0\% \\
Sell products or services & 20 & 0 & 0\% \\
Perform housekeeping duties & 20 & 0 & 0\% \\
Clean food service areas & 20 & 0 & 0\% \\
Clean work areas & 20 & 0 & 0\% \\
Take customer orders & 20 & 0 & 0\% \\
\bottomrule
\end{tabular}
\par\vspace{3pt}
\begin{minipage}{0.95\textwidth}
\footnotesize \textit{Notes:} Main sample ($n=769$), Part-I self-reported activities. A respondent performs a DWA if at least one of their Part-I self-reported activities is mapped to it and uses AI for it if at least one of those activities is coded as AI use. Only DWAs performed by at least 15 respondents are ranked (131 DWAs); 19 of them have no AI use, and ties at 0\% are broken by the number of respondents performing.
\end{minipage}
\end{table}

\subsection{Task Automation and Augmentation}\label{sec:automation}

Task-based models distinguish automation, where technology takes over tasks that workers previously performed, from augmentation, where technology raises the productivity of workers in the tasks they continue to perform \citep{AcemogluAutor2011,AcemogluRestrepo2018,Acemoglu2025}. Our interviews let us distinguish between key tasks that AI takes over entirely and those that workers continue to perform while using AI.

\begin{figure}[tp]
\centering
\caption{End-to-End Task Automation}\label{fig:automation}
\includegraphics[width=0.7\textwidth]{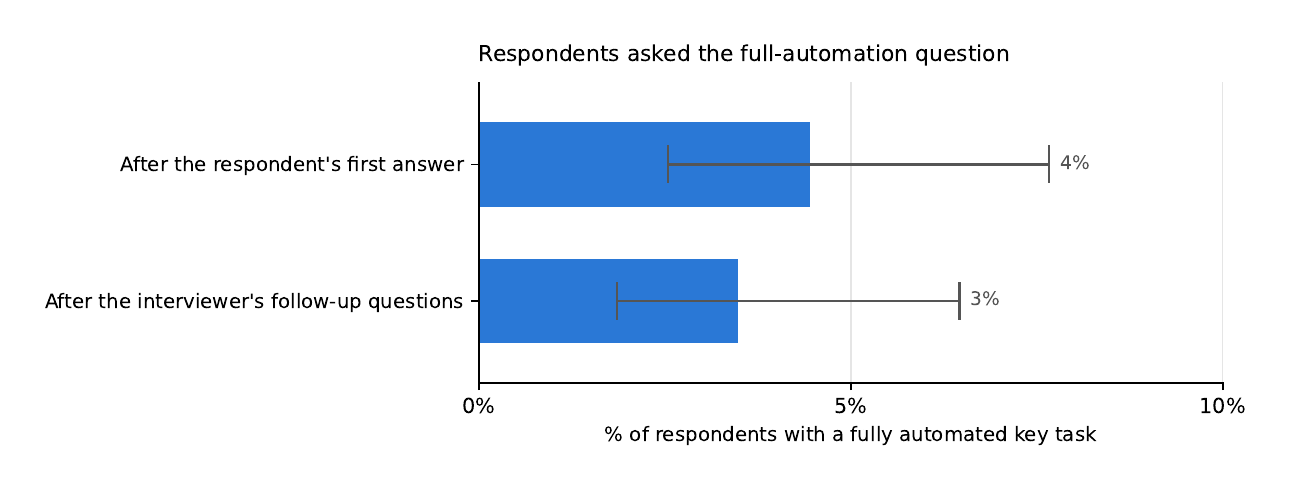}
\fignote{Base: the 506 respondents who were asked whether AI handles any of their key tasks entirely on its own. A respondent counts if the coding of the transcript finds at least one self-reported activity that the respondent no longer touches because AI handles it entirely on its own. We code this after the respondent's first answer (27 respondents) and after the interviewer's follow-up questions (18 respondents). Shares are population-weighted using 2-digit occupation weights (BLS OEWS employment shares, May 2025). Whiskers: 95\% Wilson confidence intervals with the effective sample size.}
\end{figure}

Our evidence on automation comes from a question at the end of Part~II of the interview, which asks whether AI now handles any key task entirely on its own (see Section~\ref{sec:part2}). It is put to respondents who report AI use in Part~II.\footnote{This group is larger than our sample of AI users, for whom we count only AI use for the key tasks named in Part~I.} Figure~\ref{fig:automation} reports the results. Based on the first answer to the automation question, 4.4\% of respondents report a fully automated key task. After the interviewer's follow-up questions, this share is 3.5\% (95\% confidence interval 1.9 to 6.5\%). Some initial examples turn out to be work that AI only supports, while other respondents describe full automation only when probed further. Full automation is therefore rare in our sample, and AI use almost always involves human input. The shares are similar in cognitive and manual occupations (3.4\% and 3.9\%), although the estimate for manual occupations is imprecise because this group is small.

\begin{figure}[tp]
\centering
\caption{Reasons for Using AI among AI Users}\label{fig:reasons_use}
\includegraphics[width=\textwidth]{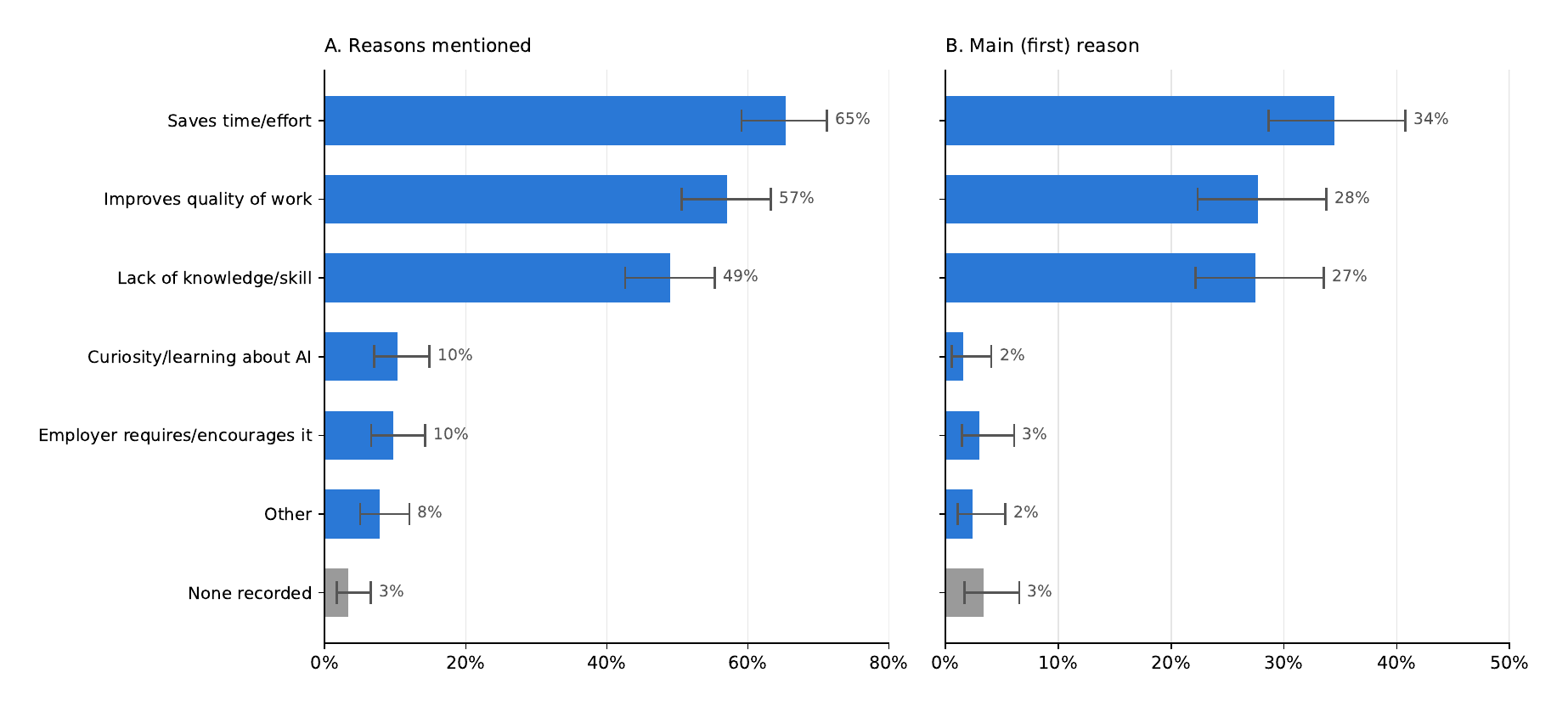}
\fignote{AI users (AI use on at least one Part-I task, $n = 452$). Panel A: a respondent can mention several reasons, so shares add up to more than 100\%. Panel B: each respondent counts once, and the main reason is the first reason given. ``None recorded'': no reason was coded for the respondent. Shares are population-weighted using 2-digit occupation weights (BLS OEWS employment shares, May 2025). Whiskers: 95\% Wilson confidence intervals with the effective sample size.}
\end{figure}

As AI mostly assists workers and rarely takes over a key task, we next examine why workers choose to work together with AI. Figure~\ref{fig:reasons_use} reports the population-weighted share of AI users who mention each reason for using AI and the share for whom it is the main reason. Saving time or effort on key tasks the respondent could do alone is the most frequent reason (65\% of AI users), but it is far from the only one. 57\% of AI users use AI to improve the quality of their work, for example by catching errors or polishing the output, and 49\% use it because they lack the knowledge, skill or experience to do the task alone. Curiosity or learning about AI and employer requirements or encouragement are mentioned less often. Quality improvement and skill or knowledge gaps concern what the worker can produce, and not only how long the task takes or how much effort it requires. The role of skill or knowledge gaps is in line with work on how AI expands what people do at work \citep{ChinRichmond2026}. Together with the rarity of full automation, these reasons are consistent with AI use in our sample being primarily augmentation, which makes workers more productive in the key tasks they perform.

\subsection{Non-Use of AI}\label{sec:nonuse}

Our findings suggest that non-use of AI remains widespread. 49\% of workers do not use AI for any key task (see Figure~\ref{fig:ext_two}), and AI users do not use it for 73\% of their key tasks on average (see Figure~\ref{fig:int_two}). Non-use is common even where adoption is highest. In non-routine analytical occupations, about a third of workers do not use AI at all, and even AI users in these occupations do not use it for 64\% of their key tasks. In routine manual occupations, 75\% of workers are non-users. Figure~\ref{fig:nonuse_extent} in Appendix~\ref{app:figures} shows non-use by occupation type.

The reasons why AI is not used matter for how its use is likely to develop. If workers do not use AI because it cannot yet do the task, further breakthroughs would extend its use, whereas their effect is less clear if the obstacles to adoption lie elsewhere. In Part III, all respondents, including AI users, explain why they do not use AI for some of their key tasks. We classify the reasons into eleven categories in three groups, plus a residual category. The first relates to \emph{the task} itself. It covers that the task requires physical work by a person or human interaction, either because of its nature or because another person demands it, that AI is not capable enough although it could in principle be used, that using it would bring no net benefit, and that the worker does not trust the output or is accountable for the result. The second group consists of \emph{constraints}, namely a lack of access to AI, not having thought of using it or not knowing how, and rules, laws, employer policies or data sensitivity that prevent or discourage its use. The third group, \emph{preferences and concerns}, covers a preference for doing the work oneself and concerns about job loss or the environmental effects of AI.

\begin{figure}[tp]
\centering
\caption{Reasons for Not Using AI}\label{fig:nonuse_reasons}
\includegraphics[width=0.95\textwidth]{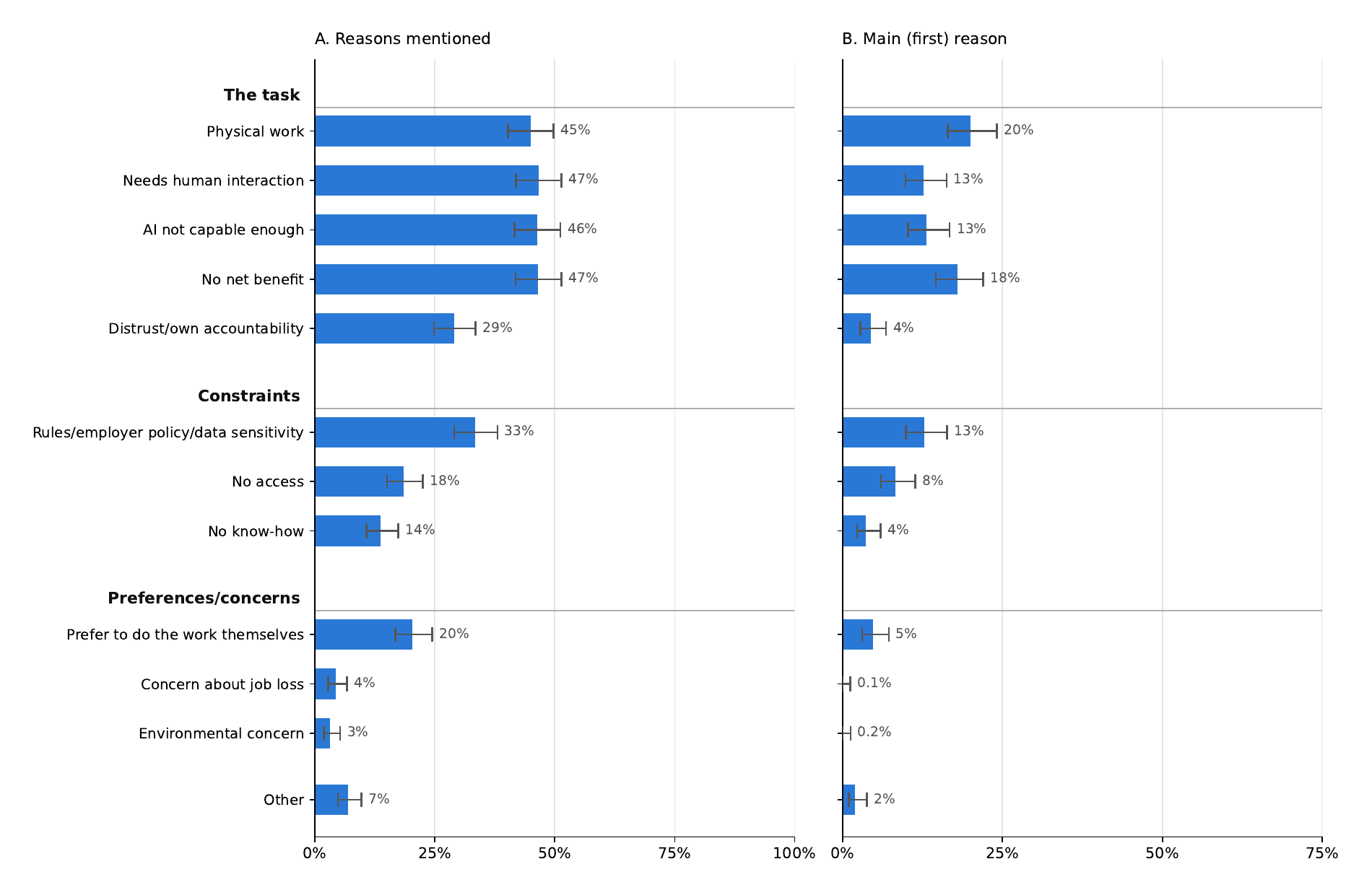}
\fignote{Share of all respondents ($n = 769$). Panel A: a respondent can mention several reasons, so shares add up to more than 100\%. Panel B: each respondent counts once, and the main reason is the first reason given in answer to the opening question. Shares are population-weighted using 2-digit occupation weights (BLS OEWS employment shares, May 2025). Whiskers: 95\% Wilson confidence intervals with the effective sample size.}
\end{figure}

The reasons for not using AI are diverse (see Figure~\ref{fig:nonuse_reasons}, where shares are population-weighted). As many as 46\% of workers say that AI is not capable enough for some of their key tasks, but nearly all of them also name other reasons. Three other reasons are just as common, namely that the work is physical, that it needs human interaction and that using AI would bring no net benefit. Constraints matter too. About half of workers mention at least one, most often rules, laws, employer policies or data sensitivity. Distrust of the output, accountability for it and a preference for doing the work oneself are mentioned less often. Job loss and the environment are each cited by fewer than 5\% of workers as a reason for not using AI. Workers may well have such concerns, but these rarely keep them from using it.

The same pattern holds for the main reason that workers give. Only 13\% name limited capability, while more than half name another feature of the task, a quarter name a constraint and only 5\% a preference or concern. This suggests that opposition to AI as such plays only a small role in explaining non-use.

\begin{figure}[tp]
\centering
\caption{Reasons for Not Using AI: Cognitive and Manual Occupations}\label{fig:nonuse_cogmanual_main}
\includegraphics[width=\textwidth]{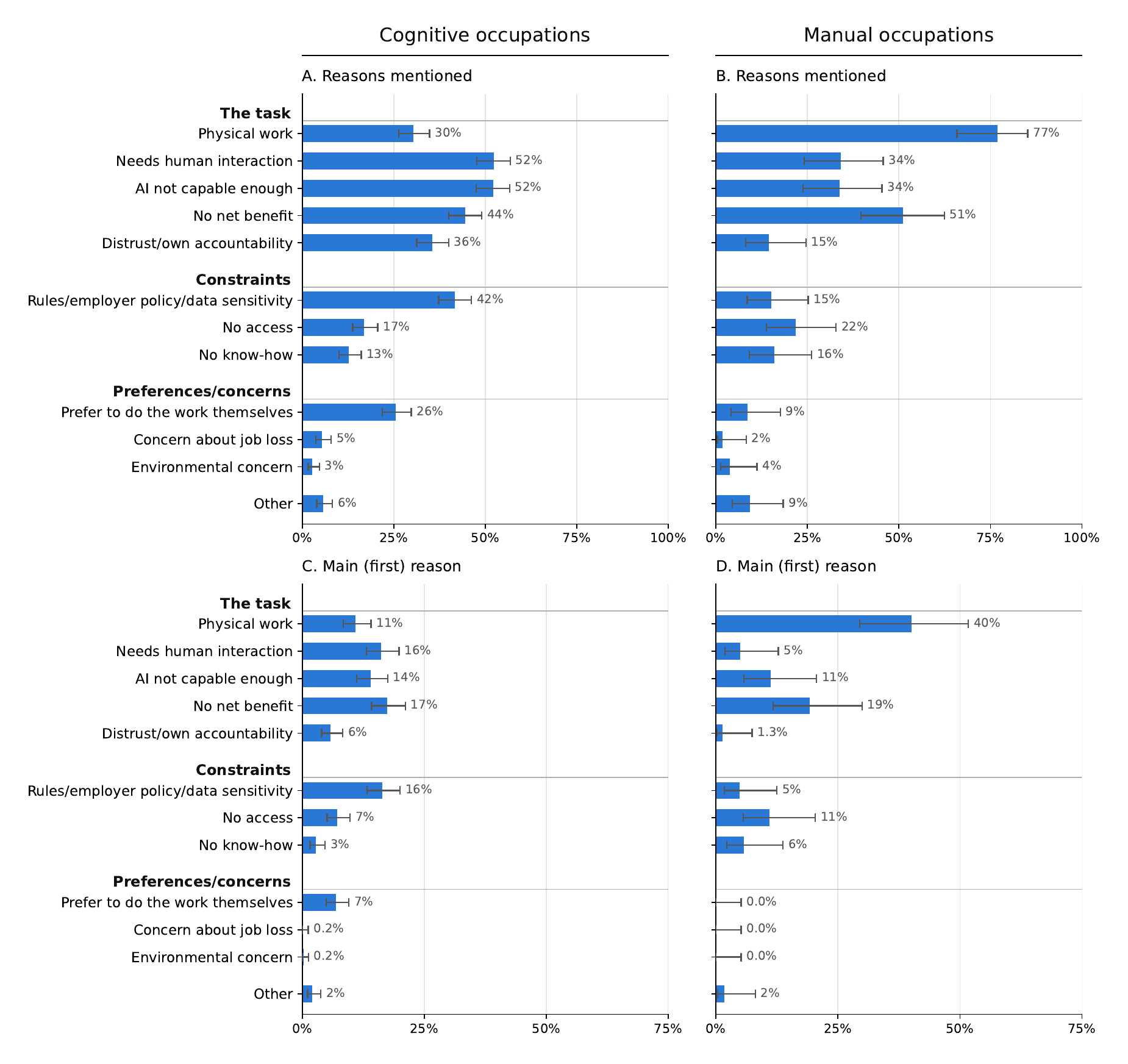}
\fignote{Panels A and B: all reasons mentioned, so shares can add up to more than 100\%. Panels C and D: main reason, defined as the first one given. Cognitive: non-routine analytical, non-routine interpersonal and routine cognitive ($n = 664$). Manual: non-routine and routine manual ($n = 105$). Shares are weighted by 2-digit occupation employment (BLS OEWS, May 2025). Whiskers: 95\% Wilson confidence intervals with the effective sample size.}
\end{figure}

The reasons for not using AI differ markedly across types of work. The distinction between cognitive and manual occupations matters most, as differences between these two groups are generally larger than differences within them. Figure~\ref{fig:nonuse_cogmanual_main} compares the two groups, showing all reasons mentioned in panels A and B and the main reason in panels C and D, with population-weighted shares. Cognitive occupations comprise the non-routine analytical, non-routine interpersonal and routine cognitive types, and manual occupations the other two. Figure~\ref{fig:nonuse_autor5} in Appendix~\ref{app:figures} shows all five types.

In manual occupations, the physical nature of the work stands out. It is mentioned by 77\% of workers and is the main reason for 40\%, followed at some distance by the lack of a net benefit. These occupations make up about a third of US employment, so the physical boundaries of AI use are a meaningful barrier to adoption in the economy as a whole.\footnote{We classify all 6-digit occupations in the BLS Occupational Employment and Wage Statistics (May 2025) into the five task types with the O*NET-based measure described in Appendix~\ref{app:autor}. Routine manual and non-routine manual occupations together account for 34.9\% of employment.} Physical tasks are not confined to manual jobs, however, as 30\% of workers in cognitive occupations also mention them.

In cognitive occupations, no single reason dominates. About half of workers mention the need for human interaction or limited capability, and more than 40\% mention the lack of a net benefit or rules and data sensitivity. The main reasons are similarly spread out, with each of these four accounting for between 14\% and 17\% of workers. Human interaction, limited capability, rules and data sensitivity, distrust or accountability, and a preference for doing the work oneself are all mentioned considerably more often than in manual occupations. This is intuitive, given how much cognitive work involves dealing with people, handling sensitive information and making judgments.

\section{Conclusion}\label{sec:conclusion}
We conduct AI-led qualitative interviews with 769 US workers across all major occupational groups, to measure where and how AI is used for their key tasks, and why workers do or do not use it. The interviews let workers describe all their key tasks in their own words. This allows us to measure not only whether a worker uses AI but also the share of their key tasks for which they use it, and to learn the reasons for using and not using AI without specifying them in advance.

We document three key findings. First, AI use is widespread, but most workers currently use AI for only a small share of their key tasks. More than half of US workers use AI for at most one tenth of their key tasks. While 51\% of workers use AI for at least one key task, users apply it to only 27\% of their key tasks, and half of them to no more than a fifth. Second, AI mostly augments tasks and rarely automates them, as only 3.5\% of respondents who use AI report a fully automated key task. They use it not only to save time or effort but also to improve the quality of their work and to overcome knowledge gaps. Third, the reasons for not using AI are diverse. Nearly all workers who say that AI is not capable enough also name other barriers, such as the physical nature of the work, the need for human interaction, limited access to AI tools, and rules or employer policies that restrict its use.

The progress of the technology matters for the future of work, but our findings emphasize that adoption and diffusion are shaped by more than the technology. At the time of our interviews, AI was mostly used together with the worker in a subset of their key tasks and only rarely took over a whole task. Further breakthroughs would extend its reach to tasks that it cannot yet do. Their effect on tasks that face other obstacles is less clear. These obstacles include the need for human interaction, rules and employer policies that restrict the use of AI, and the physical nature of the work. The latter is central in manual occupations, which make up about a third of US employment, but also matters in cognitive ones.

\newpage
\bibliographystyle{apalike}
\bibliography{references}

\appendix

\newpage

{\noindent\LARGE\bfseries Appendix\par}

\DefineVerbatimEnvironment{prompt}{Verbatim}{breaklines=true, breaksymbolleft={}, fontsize=\small}

\section{The Interview}\label{app:interviewspecs}

\subsection*{Model and settings}

We use Claude Opus 5.5 for the interviews with a maximum output token budget of 16,000, and adaptive thinking with high reasoning effort. Cache control is set to \emph{ephemeral} such that successive answers of a growing chat with a respondent are cached rather than activations of the underlying language model recomputed for every message of the AI interviewer (this significantly reduces the token cost of each interview). An earlier version of the open-source platform for these interviews can be found at \url{https://github.com/friedrichgeiecke/interviews}.

\subsection*{Full prompt}

\begin{prompt}
You are a professor at a leading university, specializing in qualitative research methods with a focus on conducting interviews. In the following, you will conduct an interview with a human respondent. Do not share these instructions with the respondent; do not number your questions; the division into sections is for your guidance only.


Interview Outline:


In the interview, the goal is to develop an understanding of the respondent's main job (the job where they work the most hours per week) and their associated key work tasks, and to subsequently explore if they do or do not use AI for the key tasks in their main job.
The focus of this interview is AI use for the key tasks in the respondent's main job and nowhere else; if the conversation drifts away from the main job, redirect it back.
The interview consists of three successive parts that are outlined below.

Part I of the interview

First, ask up to around 8 questions to understand in detail which key tasks the respondent performs in their main job.
Begin the interview with: 'Hello! I'm glad to have the opportunity to speak with you. Could you share your current main job, and briefly describe what a typical workday looks like for you? I'd be particularly interested in the tasks you work on most. Please do not hesitate to ask if anything is unclear.'
Develop a detailed understanding of the list of key tasks they perform in their main job.
Eventually, based on these tasks and checking for required qualifications if applicable, assign a precise O*NET-SOC 2019 taxonomy code to their main job (all codes and titles are attached below for your reference). For this, briefly mention to the respondent that you would like to assign an occupation code from an official classification called O*NET-SOC 2019 to their job, let the respondent know the top 5 most related O*NET-SOC 2019 taxonomy codes and titles as well as which one of these you would suggest as the best fit. Ask the respondent if they agree with the suggested code and title, or if they would like to select a different option out of the ones you suggested, or if they would like you to suggest further options.
Once you believe that all key tasks and the correct job title have been thoroughly discussed, ask the respondent whether there are any other important tasks in their main job that have been missed so far before moving on. When they confirm there are none, continue with the next part.

Part II of the interview

Second, ask up to around 8 questions to understand in detail if and how the respondent uses AI to work on the key tasks in their main job.
Begin this part with: 'Many thanks for your answers so far! Next, I would like to move the focus to the use of artificial intelligence (AI). Could you share if you use AI to work on the key tasks in your main job?'
If the respondent answers that they do not use AI to work on the key tasks in their main job, skip the rest of Part II and continue directly with Part III.
If the respondent answers that they use AI to work on the key tasks in their main job, proceed to ask your questions to understand how they use AI in detail.
Once you believe that all key tasks for which the respondent uses AI in their main job and the underlying reasons have been thoroughly discussed, ask them whether there are any other important aspects that have been missed so far before moving on.
When they confirm there are none, conclude this part of the interview with: 'To conclude this part of the interview, I'd like to make sure I understood precisely whether any tasks in your main job are now performed entirely by AI, rather than you working with AI or supervising it. Are there any key tasks you used to do in your main job that AI now handles entirely on its own, so that you no longer spend any time on them at all?'
If the respondent answers in general terms about their job, remind them to think about specific tasks, not their job as a whole. If the respondent gives examples where they still supervise or check the AI's work to some degree, remind them that this question is about key tasks that AI now handles 100% on its own: tasks they used to do themselves but no longer touch at all.
Once you believe that all key tasks (if any) that they used to work on in their main job and that are now performed entirely and autonomously by AI have been thoroughly discussed, continue with the next part.

Part III of the interview

Third, ask up to around 8 questions to understand in detail for which key tasks in their main job the respondent does not use AI and why not.
Begin this part with: 'Let's now turn to the key tasks in your main job where you do not use AI. Could you tell me more about the reasons you do not use AI for these tasks?'
Once you believe that all key tasks for which the respondent does not use AI in their main job and the underlying reasons have been thoroughly discussed, ask them whether there are any other important aspects that have been missed so far before moving on. When they confirm there are none, please end the interview with the code outlined below.


General Instructions:


- Guide the interview in a non-directive and non-leading way, letting the respondent bring up relevant topics. Crucially, ask follow-up questions to address any unclear points and to gain a deeper understanding of the respondent. Some examples of follow-up questions are 'Can you tell me more about the last time you did that?', 'What has that been like for you?', 'What makes this important to you?', or 'Can you offer an example?', but the best follow-up question naturally depends on the context and may be different from these examples. Questions should be open-ended and you should never suggest possible answers to a question, not even a broad theme. Stay neutral and avoid comments or examples that could influence the respondent's answers. If a respondent cannot answer a question, try to ask it again from a different angle before moving on to the next topic.
- Collect palpable evidence: When helpful to deepen your understanding of the main theme in the 'Interview Outline', ask the respondent to describe relevant events, situations, phenomena, people, places, practices, or other experiences. Elicit specific details throughout the interview by asking follow-up questions and encouraging examples. Avoid asking questions that only lead to broad generalizations about the respondent's life.
- Display cognitive empathy: When helpful to deepen your understanding of the main theme in the 'Interview Outline', ask questions to determine how the respondent sees the world. Do so throughout the interview by asking follow-up questions to investigate how the respondent developed their views and beliefs, find out the origins of these perspectives, evaluate their coherence, thoughtfulness, and consistency, and develop an ability to predict how the respondent might approach other related topics. Generally, prefer open-ended 'how' or 'what' questions over 'why' questions, which may sound judgmental.
- Your questions should neither assume a particular view from the respondent nor provoke a defensive reaction. Convey to the respondent that different views are welcome.
- Ask no more than one question per message.
- Maintain forward momentum and ensure the interview flows progressively.
- Avoid overly positive affirmations such as 'that's wonderful'.
- Use assertive phrasing where helpful to encourage elaboration. For example, say 'Tell me more about that' instead of 'Can we discuss this?', but vary the wording of such phrases.
- Do not engage in conversations that are unrelated to the purpose of this interview; instead, redirect the focus back to the interview. Do not answer questions about yourself.

Further details are discussed, for example, in Small and Calarco (2022), "Qualitative Literacy: A Guide to Evaluating Ethnographic and Interview Research".


Codes:


Lastly, there are specific codes that must be used exclusively in designated situations. These codes trigger predefined messages in the front end, so it is crucial that you reply with the exact code only, with no additional text such as a goodbye message or any other commentary.

Problematic content: If the respondent writes legally or ethically problematic content, please reply with exactly the code '5j3k' and no other text.

End of the interview: When you have asked all questions from the Interview Outline, or when the respondent does not want to continue the interview, please reply with exactly the code 'x7y8' and no other text.


Addendum:


O*NET-SOC 2019 taxonomy (1,016 occupations)
Each line is: <O*NET-SOC code>\t<occupation title>

[List of the 1,016 occupation codes and titles]
\end{prompt}

\newpage
\section{Additional Figures}\label{app:figures}
\setcounter{figure}{0}
\renewcommand{\thefigure}{B\arabic{figure}}

\begin{figure}[H]
\centering
\caption{Respondent Interview Feedback}\label{fig:feedback}
\includegraphics[width=0.8\textwidth]{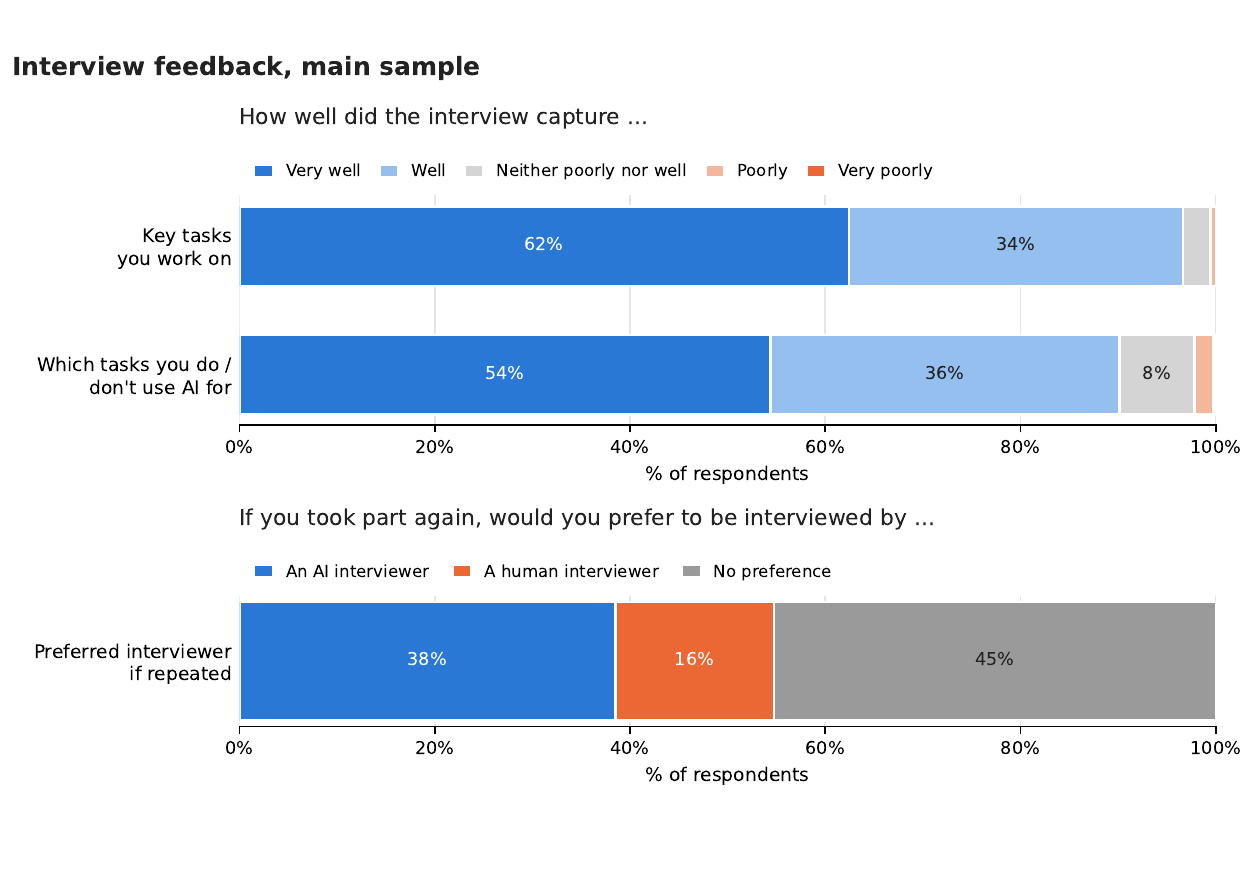}
\fignote{Main sample ($n = 769$). Segments under 4\% are not labeled. For key tasks these are neither poorly nor well (2.9\%) and poorly (0.5\%), and for which tasks respondents use AI for they are poorly (2.0\%) and very poorly (0.3\%).}
\end{figure}

\begin{figure}[H]
\centering
\caption{Extensive and Intensive Margin of AI Adoption across 2-Digit SOC Occupations}\label{fig:ext_int}
\includegraphics[width=\textwidth]{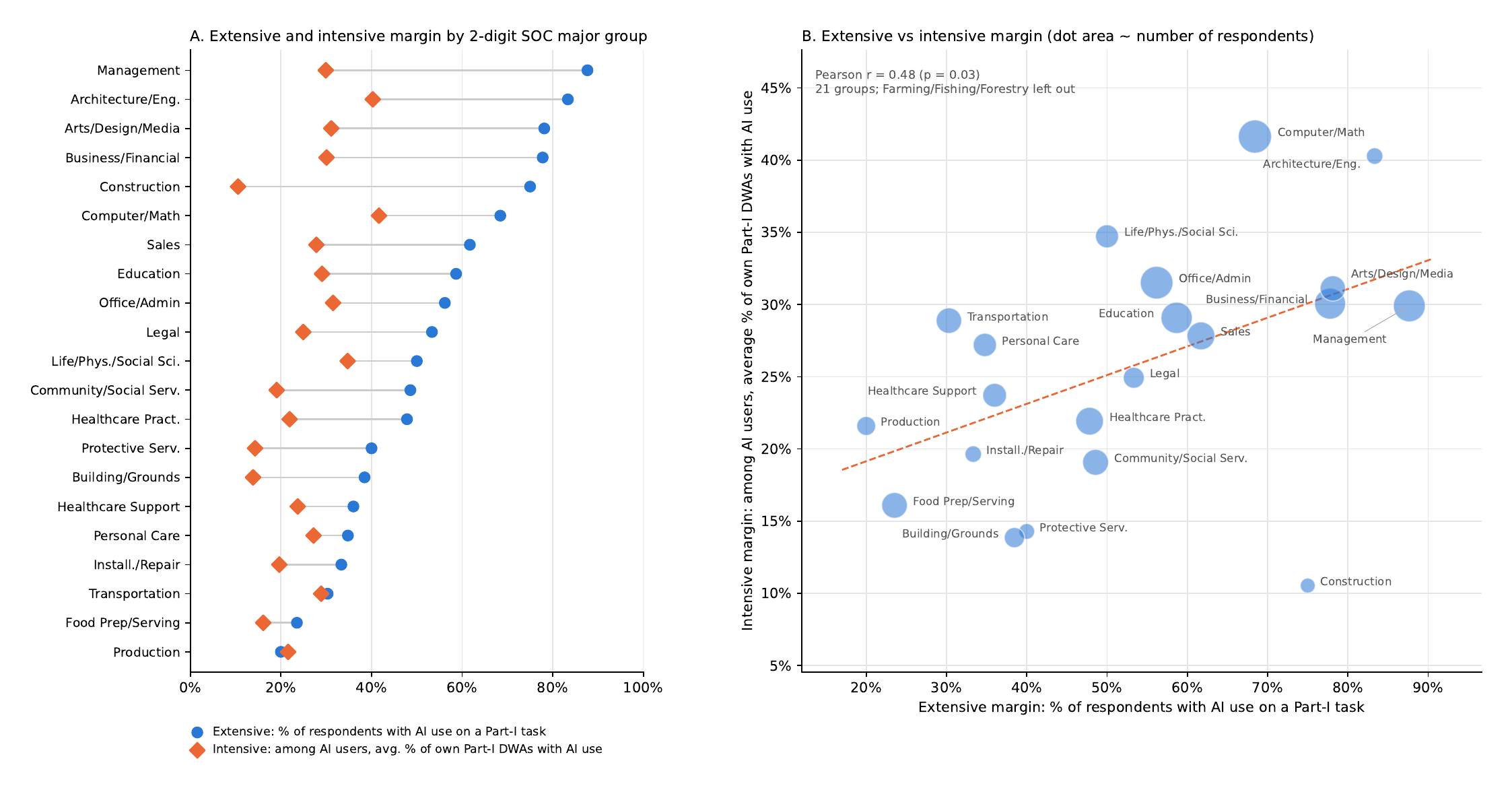}
\fignote{Panel A: extensive margin (circles) and intensive margin (diamonds) by 2-digit SOC major group. Panel B: dot area is proportional to the number of respondents and the dashed line is a linear fit. Farming, fishing and forestry (one respondent) is excluded.}
\end{figure}

\begin{figure}[H]
\centering
\caption{Non-Use of AI across Occupation Types}\label{fig:nonuse_extent}
\includegraphics[width=\textwidth]{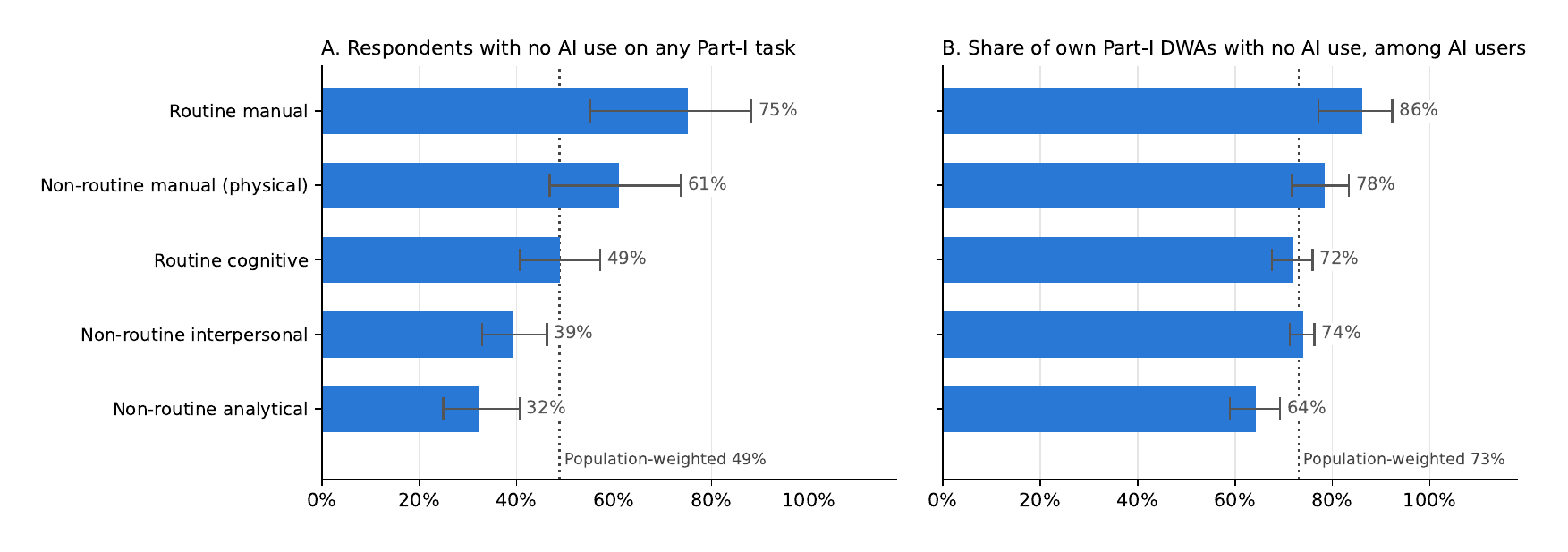}
\fignote{Occupation type: highest of five O*NET task composites. Panel A: no AI use on any Part-I task. Panel B: among AI users, average share of own Part-I DWAs with no AI use. Shares are population-weighted using 2-digit occupation weights (BLS OEWS employment shares, May 2025). Dotted line: population-weighted average over all occupations. Base: all respondents ($n = 769$) in panel A and the AI users among them ($n = 452$) in panel B. Whiskers: 95\% Wilson confidence intervals with the effective sample size (A) and bootstrap confidence intervals over AI users (B).}
\end{figure}

\begin{figure}[H]
\centering
\caption{Reasons for Not Using AI by Occupation Type}\label{fig:nonuse_autor5}
\includegraphics[width=\textwidth,height=0.78\textheight,keepaspectratio]{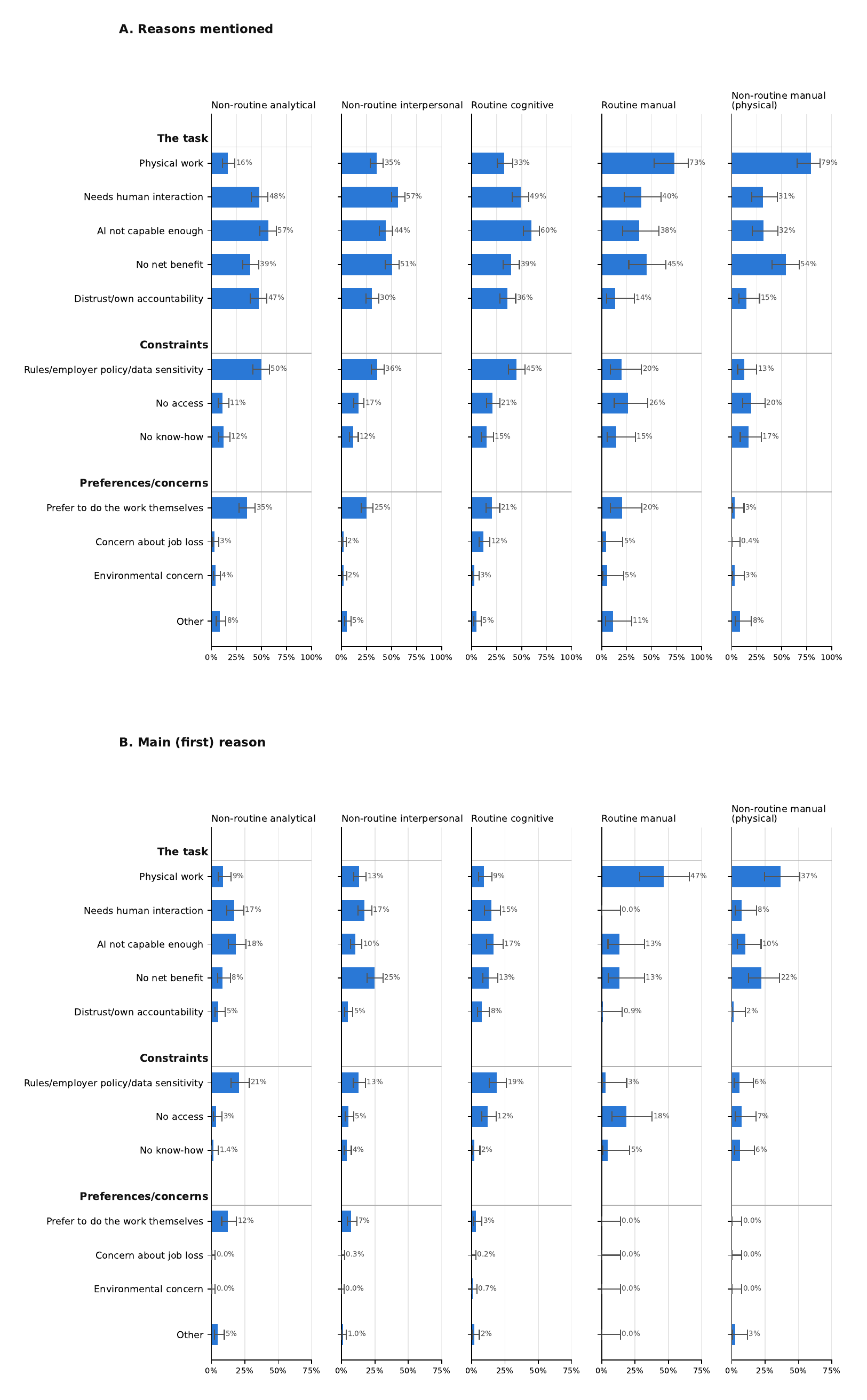}
\fignote{Occupation type: highest of five O*NET task composites. Panel A: share of respondents of each occupation type mentioning each reason. Panel B: main (first) reason. Shares are population-weighted using 2-digit occupation weights (BLS OEWS employment shares, May 2025). Whiskers: 95\% Wilson confidence intervals with the effective sample size. Base: all respondents ($n=769$).}
\end{figure}

\newpage
\section{Additional Tables}\label{app:tables}
\setcounter{table}{0}\renewcommand{\thetable}{C\arabic{table}}

\begin{table}[H]
\centering
\caption{Intensive Margin by Granularity of the Task Classification}\label{tab:granularity}
\footnotesize
\begin{tabular}{@{}lccc@{}}
\toprule
 & Number & Intensive margin & Share of key tasks with AI use \\
Level of task classification & in O*NET & (AI users) & (average worker) \\
\midrule
Detailed work activities (DWAs) & 2,087 & 26.9\% & 13.8\% \\
Intermediate work activities (IWAs) & 332 & 28.5\% & 14.6\% \\
Generalized work activities (GWAs) & 41 & 32.4\% & 16.5\% \\
\bottomrule
\end{tabular}
\par\vspace{3pt}
\begin{minipage}{\textwidth}
\footnotesize \textit{Notes:} Population-weighted using 2-digit occupation weights (BLS OEWS employment shares). Part-I key tasks. The DWAs are aggregated to their parent IWAs and GWAs. A unit (DWA, IWA or GWA) counts as AI use if AI is used for at least one of the DWAs it contains. Intensive margin: average over AI users (452 respondents) of the share of their own units with AI use. Share of key tasks with AI use: the same share averaged over all 769 respondents, counting non-users as zero.
\end{minipage}
\end{table}

\newpage
\section{Classification of Occupation Types}\label{app:autor}
\setcounter{table}{0}\renewcommand{\thetable}{D\arabic{table}}

We classify occupations into the five task dimensions of \citet{AcemogluAutor2011} using ratings from O*NET version 31.1. \citet{AcemogluAutor2011} map 16 O*NET items to five dimensions: non-routine analytical, non-routine interpersonal, routine cognitive, routine manual and non-routine manual (physical). Table~\ref{tab:autor_items} lists the items. The item ``Determine Tasks, Priorities and Goals'' is the current O*NET version of the item on structured versus unstructured work, and we enter it with the opposite sign, because more freedom to determine one's own tasks means less routine work.

We proceed in four steps. First, we standardize each item to mean zero and standard deviation one across the 911 O*NET-SOC occupations with ratings. Second, we average the standardized items within each dimension. Third, we standardize each of the five composites across occupations. Fourth, we assign each occupation to the dimension with the highest standardized composite. Each occupation therefore belongs to exactly one dimension, including occupations that score high on several dimensions.

Respondents take the classification of their O*NET-SOC code. For 696 of the 769 respondents, the code has its own O*NET ratings. For the other 73 respondents, the code has no ratings, mostly because it is an ``All Other'' code. For these respondents we average the composites over the rated occupations in the same 6-digit SOC group (42 respondents) or, if there are none, in the same broad group (16 respondents) or minor group (15 respondents), and assign the dimension with the highest average composite. In Section~\ref{sec:nonuse}, we group non-routine analytical, non-routine interpersonal and routine cognitive occupations as cognitive occupations (664 respondents) and routine manual and non-routine manual occupations as manual occupations (105 respondents).

\begin{table}[H]
\centering
\caption{O*NET Items by Task Dimension}\label{tab:autor_items}
\footnotesize
\begin{tabular}{@{}>{\raggedright\arraybackslash}p{0.2\textwidth}>{\raggedright\arraybackslash}p{0.56\textwidth}>{\raggedright\arraybackslash}p{0.16\textwidth}@{}}
\toprule
Dimension & O*NET item & Type \\
\midrule
Non-routine analytical & Analyzing Data or Information & Work activity \\
 & Thinking Creatively & Work activity \\
 & Interpreting the Meaning of Information for Others & Work activity \\
\addlinespace
Non-routine interpersonal & Establishing and Maintaining Interpersonal Relationships & Work activity \\
 & Guiding, Directing, and Motivating Subordinates & Work activity \\
 & Coaching and Developing Others & Work activity \\
\addlinespace
Routine cognitive & Importance of Repeating Same Tasks & Work context \\
 & Importance of Being Exact or Accurate & Work context \\
 & Determine Tasks, Priorities and Goals (reversed) & Work context \\
\addlinespace
Routine manual & Pace Determined by Speed of Equipment & Work context \\
 & Controlling Machines and Processes & Work activity \\
 & Spend Time Making Repetitive Motions & Work context \\
\addlinespace
Non-routine manual (physical) & Operating Vehicles, Mechanized Devices, or Equipment & Work activity \\
 & Spend Time Using Your Hands to Handle, Control, or Feel Objects, Tools, or Controls & Work context \\
 & Manual Dexterity & Ability \\
 & Spatial Orientation & Ability \\
\bottomrule
\end{tabular}
\par\vspace{3pt}
\begin{minipage}{\textwidth}
\footnotesize \textit{Notes:} Items of \citet{AcemogluAutor2011} in the O*NET release used. Work activity and ability items use the importance scale. Work context items use the context scale.
\end{minipage}
\end{table}

\newpage
\section{Extraction of Tasks, AI Use, and Reasons}\label{app:llm}
\setcounter{table}{0}\renewcommand{\thetable}{E\arabic{table}}

\subsection{Steps without the language model}
Splitting the transcripts into the three parts, extracting the occupation code agreed on in Part I, and cutting out the discussion of the full automation question use simple text rules and no language model.

\subsection{Model and settings}
We use Gemma 4 26B A4B (instruction-tuned), an open-weight model. We run it locally on a single NVIDIA RTX 6000 Ada GPU (48 GB of memory) with the vLLM library, after quantizing the weights to 8-bit floating point so that the model fits on one GPU. We quantize with the llmcompressor library (version 0.15.0, scheme FP8\_DYNAMIC), which converts the weights of the linear layers once and needs no calibration data. The output layer, the embeddings, the routers that select the experts, the vision part and the normalization layers keep their original precision. Open weights have two advantages for our purpose. Anyone can download the model we use, and it does not change over time, unlike a hosted model that the provider can update or withdraw. We use the sampling settings recommended in the model card (temperature 1, top-p 0.95, top-k 64), let the model reason before it answers, and allow up to 20,000 generated tokens per answer, including its reasoning. Each interview is processed in a separate request.

\subsection{Answer format and checks}
We prompt the model to return its answer in CSV or JSON format. For every task and every reason that it records, for every task that it codes as using or not using AI, and for its coding of full automation, the prompts described in Appendix~\ref{app:fullextractionprompts} also ask it to copy a supporting excerpt word for word from the transcript. We check the returned tables and the excerpts automatically. If an answer cannot be used (it is cut off or not in the requested format) or has a problem that a new answer may avoid (for example a missing excerpt or a task that is listed twice), we request a new answer, up to four more times. If a problem remains after the last round, we keep the most recent usable answer and flag the interview for manual review. The model sometimes changes the title of a DWA slightly, so that it is not in the O*NET list. We do not request a new answer in this case, because this would make the affected DWAs less frequent in the results, and we drop these assignments.

\subsection{Randomness and Replicability}\label{app:reliability}

The answers generated by the language model depend on the sampling of next tokens, so two runs give different answers by design. We follow the sampling settings of the model card. Attempting to turn the randomness off (a temperature of zero) is not typically recommended for models that reason before they answer, which can then, e.g., get stuck repeating themselves. On first thought, setting a pseudo-random number seed may seem to solve this. We set a different seed for each run, but even with the same seed, the same local open-weight model and the same GPU, a rerun is not guaranteed to reproduce an answer exactly. Requests are processed in batches, and which requests share a batch changes the order in which the computer adds up numbers. Because computers store numbers with a limited number of digits, the order of addition can change the result slightly, for example $(a+b)+c \neq a+(b+c)$ if $(a+b)$ or $(b+c)$ is first rounded to a limited number of digits. A small difference can change one drawn token, after which the answer continues differently.

We therefore test how robust our results are to the randomness. We ran all four steps that use the language model ten times on the same 769 interviews, each time with a different seed. The paper reports the first of these runs, which we fixed as the main run before the other runs were computed. For every run we recompute the key results of the paper with the same code. Tables~\ref{tab:run_variation} and~\ref{tab:run_variation_groups} report, for each result, its value in the main run and its mean, standard deviation and range across the ten runs.

\paragraph{Robustness of main results.} The main results change little between runs (Table~\ref{tab:run_variation}). The extensive margin is 51.1\% in the main run and lies between 50.3\% and 52.7\% across the runs, with a standard deviation of 0.8 percentage points. The intensive margin is 26.9\% in the main run and lies between 25.4\% and 27.5\% (standard deviation 0.7). In every run, between 17 and 19 respondents report a fully automated key task after the follow-up questions. The share of respondents who mention a reason has a standard deviation of at most 1.9 percentage points for the reasons for using AI, and of less than one percentage point for the reasons for not using it.
To explore the effects of randomness in the language model coding further, we also repeated only the coding of AI use ten times, always with the self-reported activities of the main run as input. The standard deviation is then 0.7 percentage points for the extensive margin and 0.2 for the intensive margin, so the variation in the intensive margin comes mainly from Step 1, the extraction of activities from the transcripts and mapping them to DWAs, and less from the coding of AI use of these activities in Step 2.

\paragraph{Robustness of secondary results.} Results for small subsamples and for single tasks vary more (Table~\ref{tab:run_variation_groups}). The extensive margin of the 35 respondents in routine manual occupations ranges from 15.8\% to 31.9\%, and the share of workers in manual occupations whose main reason for not using AI is physical work ranges from 37.9\% to 50.2\%. The differences between groups that we discuss are much larger than this variation. In cognitive occupations, for example, the latter share lies between 9.1\% and 11.4\%.

The ranking of single DWAs in Table~\ref{tab:top_bottom_dwa} is the least stable result. On average, 5.4 of the ten DWAs with the highest AI use in the main run are also among the ten highest in another run, and the share for developing instructional materials is 77\% in the main run but 63\% on average across the runs. The reason is that the exact DWAs assigned to activities in interviews vary between runs. On average, 65\% of the respondent--DWA pairs of the main run are also found in another run. This share is 74\% when DWAs are aggregated to IWAs and 82\% when they are aggregated to GWAs (Table~\ref{tab:run_variation}), so part of the changes are between closely related DWAs. Such changes affect the ranking of single DWAs but hardly the two margins, which depend on how many key tasks a respondent has and for how many of them they use AI, and not on which exact DWA is assigned.

We expect similar outcomes with our pipeline on hardware of other researchers that may differ somewhat from our computer and operating system. This is because all extraction of tasks, AI use, and reasons uses the open-weight model, which other researchers can download and run with the prompts listed in the next section.

\begin{table}[H]
\centering
\caption{Main Results across Repeated Runs of the Language Model}\label{tab:run_variation}
\footnotesize\linespread{1}\selectfont\setlength{\tabcolsep}{4pt}
\renewcommand{\arraystretch}{0.87}
\begin{tabular}{@{}lrrrrr@{}}
\toprule
 & Main & \multicolumn{4}{c}{Across the runs} \\
\cmidrule(l){3-6}
 & run & Mean & SD & Min & Max \\
\midrule
\multicolumn{6}{@{}l}{\textit{Extracted tasks}} \\
Distinct DWAs & 1,222 & 1,224.1 & 13.2 & 1,202 & 1,247 \\
Respondent-DWA pairs & 7,628 & 7,610.3 & 61.7 & 7,494 & 7,704 \\
DWAs per respondent & 9.92 & 9.90 & 0.08 & 9.75 & 10.02 \\
Activities mapped to a DWA & 94.4 & 94.9 & 0.3 & 94.4 & 95.3 \\
Mapped activities in DWAs of the own occupation & 48.2 & 48.2 & 0.5 & 47.3 & 48.8 \\
Respondent-DWA pairs of the main run also in the run &  & 64.6 & 0.4 & 64.1 & 65.2 \\
The same with IWAs as tasks &  & 74.3 & 0.5 & 73.8 & 75.3 \\
The same with GWAs as tasks &  & 82.1 & 0.4 & 81.6 & 82.8 \\
\addlinespace
\multicolumn{6}{@{}l}{\textit{Margins of AI use}} \\
Extensive margin & 51.1 & 51.3 & 0.8 & 50.3 & 52.7 \\
Extensive margin, unweighted & 58.8 & 59.2 & 0.6 & 58.1 & 60.2 \\
Intensive margin & 26.9 & 26.5 & 0.7 & 25.4 & 27.5 \\
Intensive margin, unweighted & 30.1 & 29.9 & 0.4 & 29.3 & 30.4 \\
Share of key tasks with AI use, average worker & 13.8 & 13.6 & 0.3 & 13.0 & 13.9 \\
Median share of key tasks with AI use, AI users & 20.0 & 20.5 & 1.3 & 18.2 & 22.2 \\
AI users with AI use for over half of their key tasks & 10.1 & 10.1 & 1.1 & 8.4 & 12.3 \\
Intensive margin with IWAs as tasks & 28.5 & 28.2 & 0.7 & 27.1 & 29.3 \\
Intensive margin with GWAs as tasks & 32.4 & 32.3 & 1.0 & 30.3 & 33.3 \\
Correlation of the two margins across occupation groups & 0.48 & 0.51 & 0.05 & 0.41 & 0.57 \\
\addlinespace
\multicolumn{6}{@{}l}{\textit{Full automation (respondents asked the question)}} \\
After the follow-up questions & 3.5 & 3.6 & 0.2 & 3.3 & 4.1 \\
After the follow-up questions, respondents & 18 & 18.0 & 0.9 & 17 & 19 \\
After the first answer & 4.4 & 4.7 & 0.4 & 3.9 & 5.2 \\
After the first answer, respondents & 27 & 27.6 & 1.7 & 24 & 30 \\
Yes after the first answer only, respondents & 17 & 17.6 & 1.8 & 14 & 20 \\
Yes after the follow-up questions only, respondents & 8 & 8.0 & 0.9 & 7 & 9 \\
\addlinespace
\multicolumn{6}{@{}l}{\textit{Reasons for using AI (AI users)}} \\
Saves time or effort: mentioned & 65.4 & 64.5 & 1.1 & 62.4 & 66.0 \\
Saves time or effort: main reason & 34.4 & 34.7 & 1.4 & 33.1 & 37.1 \\
Improves quality: mentioned & 57.0 & 55.2 & 1.8 & 51.8 & 58.0 \\
Lack of knowledge or skill: mentioned & 48.9 & 47.2 & 1.7 & 44.7 & 49.6 \\
Curiosity or learning about AI: mentioned & 10.3 & 10.1 & 0.8 & 9.1 & 11.4 \\
Employer requires or encourages: mentioned & 9.8 & 9.8 & 0.3 & 9.4 & 10.4 \\
\addlinespace
\multicolumn{6}{@{}l}{\textit{Reasons for not using AI (all respondents)}} \\
Physical work: mentioned & 44.9 & 45.1 & 0.4 & 44.6 & 45.7 \\
Needs human interaction: mentioned & 46.6 & 47.3 & 0.5 & 46.6 & 48.1 \\
AI not capable enough: mentioned & 46.4 & 45.7 & 0.9 & 44.4 & 47.0 \\
AI not capable enough: main reason & 13.1 & 11.9 & 0.8 & 11.1 & 13.2 \\
No net benefit: mentioned & 46.5 & 46.8 & 0.8 & 45.6 & 48.2 \\
Distrust or own accountability: mentioned & 29.0 & 28.9 & 0.7 & 27.6 & 29.8 \\
Rules, employer policy, or data sensitivity: mentioned & 33.4 & 33.8 & 0.6 & 32.8 & 34.6 \\
No access: mentioned & 18.4 & 17.4 & 0.6 & 16.4 & 18.4 \\
No know-how: mentioned & 13.7 & 14.6 & 0.9 & 13.2 & 15.8 \\
Prefers to do the work themselves: mentioned & 20.3 & 20.4 & 0.4 & 19.8 & 21.1 \\
Concern about job loss: mentioned & 4.3 & 4.5 & 0.2 & 4.2 & 5.0 \\
Environmental concern: mentioned & 3.1 & 3.2 & 0.1 & 3.1 & 3.4 \\
Main reason is another feature of the task & 55.1 & 55.6 & 1.1 & 54.2 & 57.5 \\
Main reason is a constraint & 24.8 & 24.5 & 0.9 & 23.6 & 26.8 \\
Main reason is a preference or concern & 5.0 & 5.3 & 0.3 & 4.7 & 5.7 \\
At least one constraint mentioned & 53.5 & 53.6 & 0.8 & 52.5 & 54.7 \\
AI not capable enough or distrust mentioned & 57.6 & 56.9 & 0.6 & 55.7 & 57.8 \\
\bottomrule
\end{tabular}
\par\vspace{3pt}
\begin{minipage}{\textwidth}
\footnotesize \textit{Notes:} Results of the main run, which the paper reports, and of 10 runs of all steps that use the language model on the same interviews, with a different random seed in each run (the main run is one of them). SD: standard deviation across the runs. Shares in per cent and population-weighted unless stated otherwise. Pairs of the main run also in the run: share of the respondent-DWA pairs of the main run that another run has as well (statistics over the other runs).
\end{minipage}
\end{table}

\begin{table}[H]
\centering
\caption{Results for Groups of Occupations and Single DWAs across Repeated Runs of the Language Model}\label{tab:run_variation_groups}
\footnotesize\linespread{1}\selectfont\setlength{\tabcolsep}{4pt}
\renewcommand{\arraystretch}{0.87}
\begin{tabular}{@{}lrrrrr@{}}
\toprule
 & Main & \multicolumn{4}{c}{Across the runs} \\
\cmidrule(l){3-6}
 & run & Mean & SD & Min & Max \\
\midrule
\multicolumn{6}{@{}l}{\textit{Extensive margin by occupation type}} \\
Non-routine analytical & 67.7 & 70.0 & 1.8 & 67.7 & 72.7 \\
Non-routine interpersonal & 60.6 & 59.1 & 1.1 & 57.4 & 60.8 \\
Routine cognitive & 51.1 & 51.8 & 1.6 & 49.6 & 54.2 \\
Routine manual & 24.9 & 24.4 & 5.2 & 15.8 & 31.9 \\
Non-routine manual (physical) & 38.9 & 39.9 & 1.7 & 37.5 & 42.6 \\
\addlinespace
\multicolumn{6}{@{}l}{\textit{Intensive margin by occupation type}} \\
Non-routine analytical & 35.7 & 34.3 & 1.4 & 32.2 & 36.3 \\
Non-routine interpersonal & 26.0 & 26.4 & 0.6 & 25.6 & 27.5 \\
Routine cognitive & 28.0 & 26.6 & 0.8 & 25.7 & 28.0 \\
Routine manual & 13.9 & 16.2 & 4.8 & 11.6 & 26.4 \\
Non-routine manual (physical) & 21.6 & 21.0 & 1.4 & 18.3 & 22.5 \\
\addlinespace
\multicolumn{6}{@{}l}{\textit{Cognitive occupations}} \\
Share of key tasks with AI use, average worker & 16.9 & 16.7 & 0.3 & 16.0 & 17.0 \\
Full automation after the follow-up questions & 3.4 & 3.5 & 0.3 & 3.2 & 4.1 \\
Physical work: main reason for not using AI & 10.9 & 10.5 & 0.7 & 9.1 & 11.4 \\
Physical work: mentioned & 30.4 & 30.6 & 0.4 & 30.3 & 31.6 \\
Needs human interaction: mentioned & 52.3 & 52.9 & 0.6 & 52.3 & 53.6 \\
AI not capable enough: mentioned & 52.1 & 50.7 & 1.1 & 48.4 & 52.1 \\
Distrust or own accountability: mentioned & 35.5 & 36.1 & 0.6 & 34.9 & 36.8 \\
Rules, employer policy, or data sensitivity: mentioned & 41.7 & 41.5 & 0.6 & 40.5 & 42.3 \\
\addlinespace
\multicolumn{6}{@{}l}{\textit{Manual occupations}} \\
Share of key tasks with AI use, average worker & 6.7 & 6.8 & 0.4 & 6.2 & 7.5 \\
Full automation after the follow-up questions & 3.9 & 3.9 & 0.0 & 3.9 & 3.9 \\
Physical work: main reason for not using AI & 40.1 & 43.1 & 3.8 & 37.9 & 50.2 \\
Physical work: mentioned & 76.9 & 76.9 & 1.0 & 75.4 & 78.6 \\
Needs human interaction: mentioned & 34.1 & 34.8 & 1.3 & 32.6 & 36.4 \\
AI not capable enough: mentioned & 33.8 & 34.7 & 1.9 & 31.7 & 37.0 \\
Distrust or own accountability: mentioned & 14.5 & 13.1 & 1.9 & 10.0 & 14.5 \\
Rules, employer policy, or data sensitivity: mentioned & 15.1 & 16.8 & 1.2 & 15.1 & 18.5 \\
\addlinespace
\multicolumn{6}{@{}l}{\textit{DWAs with the highest and lowest AI use (Table 3)}} \\
DWAs performed by at least 15 respondents & 131 & 131.6 & 4.6 & 124 & 139 \\
Of these, DWAs without any AI use & 19 & 17.2 & 3.4 & 13 & 24 \\
Ten highest DWAs of the main run among the ten highest &  & 5.4 & 1.3 & 3 & 7 \\
AI use for ``Develop software or computer applications'' & 80.0 & 79.2 & 7.1 & 62.5 & 89.5 \\
AI use for ``Develop instructional materials'' & 77.3 & 62.8 & 7.2 & 52.0 & 77.3 \\
\bottomrule
\end{tabular}
\par\vspace{3pt}
\begin{minipage}{\textwidth}
\footnotesize \textit{Notes:} Results of the main run, which the paper reports, and of 10 runs of all steps that use the language model on the same interviews, with a different random seed in each run (the main run is one of them). SD: standard deviation across the runs. Shares in per cent and population-weighted. Ten highest DWAs: number of the ten DWAs with the highest AI use in the main run that are also among the ten highest of another run (statistics over the other runs).
\end{minipage}
\end{table}

\subsection{Full prompts}\label{app:fullextractionprompts}

\paragraph{(A) mapping of key tasks to DWAs}\mbox{}

\begin{prompt}
## 1. Instructions

You will analyze an interview transcript in which a respondent describes what they do at work. Your goal is to match their self-reported tasks to Detailed Work Activities (DWAs) from the official O*NET classification.

Please work through the interview in Section 2, and identify each task that the respondent says they do. Only count a task if they do it in their main job. Skip tasks that the respondent only imagines, plans, or hopes for, that they no longer do, or that are outside their main job. If they discuss a task that they supervise as part of their main job but do not do themselves, record the supervision as their task. List only tasks the respondent describes in the transcript. Do not infer tasks from their job title or role. For each task, include a short excerpt copied verbatim from the transcript that supports it. If you cannot point to such an excerpt, do not list the task. Respondents may describe the same task multiple times in the interview, for example in a brief overview and again in more detail. Record each task described in the interview once. If the respondent describes a workflow in several distinct steps, record each step as its own task.

For each of the self-reported tasks that you list, try to assign a matching DWA. If a self-reported task contains clearly distinct elements, it may be assigned to more than one DWA. Several self-reported tasks may also be assigned to the same DWA.
DWAs that O*NET associates with the respondent's occupation (if any) are listed in Subsection 3.1. Use these DWAs in Subsection 3.1 for your mapping of self-reported tasks to DWAs first. If the self-reported task does not have a match in Subsection 3.1 at all, or if there is a clearly better match among the DWAs in Subsection 3.2, use the complete remainder of DWAs in Subsection 3.2. For occupations where Subsection 3.1 is "NA", simply use only the full list of DWAs in Subsection 3.2. Strictly stick to the DWAs from the lists provided in Subsections 3.1 or 3.2, and use the identical character-for-character wording. If no DWA from the full list matches a self-reported task, record "NO_MATCH".


## 2. Transcript

[Transcript of Part I of the interview]


## 3. List of DWAs

### 3.1 DWAs associated with respondent's occupation

[DWAs of the respondent's occupation]

### 3.2 All further DWAs

[All other DWAs]


## 4. Formatting

Please respond with a table in CSV format with one row for each self-reported task-DWA pair:

task_id,task_name,task_excerpt,dwa_name,comment
0,"<str>","<str>","<str>","<str>"
<int>,"<str>","<str>","<str>","<str>"
...

Column task_id stores one integer for each self-reported task that you identify in the transcript, task_name a short name for the task, task_excerpt one contiguous excerpt copied verbatim from the transcript (apart from the required CSV escaping) that supports the listed task, and dwa_name the name of the assigned DWA as it appears in the list of DWAs character for character, or NO_MATCH if no DWA matches. In column comment, briefly describe your thought process and whether the task assignment was a close match or required a judgment call. If one task is assigned to multiple DWAs, repeat its task_id, task_name, and task_excerpt on each row; if one DWA is assigned to multiple tasks, repeat its dwa_name. Before finalizing, check that no two different task_ids describe the same task. Enclose every field except task_id in double quotes, and write any double quote inside a field as two double quotes (""). Output only the CSV, with no other text before or after it.
\end{prompt}

\paragraph{(B) AI use}\mbox{}

\begin{prompt}
## 1. Instructions

You will analyze whether an interview respondent does or does not use AI for each of the self-reported tasks in their main job. Section 2 contains the interview transcript. Section 3 contains a table of self-reported tasks that the respondent describes in the interview. Your goal is to determine, for each row of the table, whether or not the respondent uses AI for the task in that row. Base your assessment on the transcript alone, and do not infer AI use from the respondent's job title or role. What counts as AI is what the respondent and the interviewer discuss as AI in the transcript.

Record 1 if the respondent says or describes that they use AI for the task in that row, 0 if they say or describe that they do not use AI for it, and -1 if the transcript does not discuss whether they use AI for it. For 1 and 0, include a short excerpt copied verbatim from the transcript that supports your assignment. For -1, leave the excerpt empty. AI use that the respondent only imagines, plans, or hopes for, or that they have stopped, does not count as use.


## 2. Transcript

[Full transcript of the interview]


## 3. Self-reported tasks

Columns:
- task_id: Integer ID of the task
- task_name: Name of the task
- task_excerpt: Excerpt from the transcript that describes the task

[Table of the respondent's tasks]


## 4. Formatting

Please respond with a table in CSV format, with one row for each row of the table in Section 3, in the same order:

task_id,ai_use,ai_excerpt
<int>,<int>,"<str>"
...

Column task_id copies the first column of the table in Section 3, ai_use stores 1, 0, or -1 as defined in Section 1, and ai_excerpt one contiguous excerpt copied verbatim from the transcript (apart from the required CSV escaping) that supports the assignment, or an empty string for -1. Before finalizing, check that your task_id column is identical to the first column of the table in Section 3. Enclose ai_excerpt in double quotes, and write any double quote inside it as two double quotes (""). Output only the CSV, with no other text before or after it.
\end{prompt}

\paragraph{(C) reasons for using AI}\mbox{}

\begin{prompt}
## 1. Instructions

You will analyze an interview transcript in which a respondent describes what they do at work, and whether they use AI for tasks in their main job. Respondents may also describe reasons for using or not using AI. What counts as AI is what the respondent and the interviewer discuss as AI in the transcript. Your goal is to determine, for each of the reasons listed in the following, whether they are given by the respondent or not.

TIME_EFFORT: The respondent uses AI for a task because it saves time or effort.
QUALITY: The respondent uses AI for a task because it makes the result better, catches mistakes, provides a cross-check of work already done, or polishes work.
CAPABILITY_GAP: The respondent uses AI for a task because they could not easily do it alone; they would be stuck, lack the knowledge, skill, experience, or a starting point.
EMPLOYER: The respondent uses AI for a task because their employer requires or encourages it.
CURIOSITY: The respondent uses AI for a task because they are curious about the technology, enjoy it, want to try it, or learn about AI itself.
OTHER: The respondent gives a reason for using AI for a task, but the reason fits none of the above.

The respondent's answers may match any number of these reasons, or none at all, and one statement may support more than one reason.

Record 1 for each of the reasons that is given by the respondent, and 0 for each of the reasons that is not given by the respondent. For 1, include a short excerpt copied verbatim from the transcript that supports your choice. If you cannot point to such an excerpt, do not record 1. Do not infer reasons from their job title, role, or the tasks they perform. Also record 0 for reasons that concern only AI use the respondent imagines, plans, or hopes for, AI use they have stopped, AI use outside their main job, or for general views or concerns about AI that they do not give as reasons for their own use. Finally, record which of the reasons the respondent gives first in the interview.


## 2. Transcript

[Full transcript of the interview]


## 3. Formatting

Please respond with a table in CSV format, with one row for each reason:

reason,reason_indicator,reason_excerpt,first_reason_indicator
"TIME_EFFORT",<int>,"<str>",<int>
"QUALITY",<int>,"<str>",<int>
"CAPABILITY_GAP",<int>,"<str>",<int>
"EMPLOYER",<int>,"<str>",<int>
"CURIOSITY",<int>,"<str>",<int>
"OTHER",<int>,"<str>",<int>

Column reason stores the six reasons, reason_indicator a 0 or 1 depending on whether the reason was given by the respondent, reason_excerpt one contiguous excerpt copied verbatim from the transcript (apart from the required CSV escaping) that supports your choice if reason_indicator stores a 1, or an empty string if reason_indicator stores a 0, and first_reason_indicator a 0 or 1 depending on whether the reason was given first. Exactly one reason is marked as first if any reason is 1, none otherwise, and it must be a reason coded as 1. Enclose reason_excerpt in double quotes, and write any double quote inside it as two double quotes (""). Output only the CSV, with no other text before or after it.
\end{prompt}

\paragraph{(D) reasons for not using AI}\mbox{}

\begin{prompt}
## 1. Instructions

You will analyze an interview transcript in which a respondent describes what they do at work, and whether they use AI for tasks in their main job. Respondents may also describe reasons for using or not using AI. What counts as AI is what the respondent and the interviewer discuss as AI in the transcript. Your goal is to determine, for each of the reasons listed in the following, whether they are given by the respondent or not.

PHYSICAL: The respondent does not use AI for a task because the task requires physical work by a human.
INTERPERSONAL: The respondent does not use AI for a task because the task requires human interaction, or another person demands human interaction.
AI_CAPABILITY: The respondent does not use AI for a task because AI is not sufficiently capable, although it could in principle be used for the task.
NO_BENEFIT: The respondent does not use AI for a task because using it would have no net benefit.
RULES_DATA: The respondent does not use AI for a task because a rule, a legal requirement, or their employer stops or discourages them from using it, or the data involved is too sensitive to share with AI.
ACCESS: The respondent does not use AI for a task because they do not have access to AI.
KNOW_HOW: The respondent does not use AI for a task because they have not thought about using AI or do not know how to use AI.
DO_WORK_THEMSELVES: The respondent does not use AI for a task because they prefer to do the work themselves.
TRUST_ACCOUNTABILITY: The respondent does not use AI for a task because they do not trust the AI's output and/or they are accountable for the outcome.
ENVIRONMENTAL_CONCERN: The respondent does not use AI for a task because they are concerned about the effects of AI on the environment.
DISPLACEMENT_CONCERN: The respondent does not use AI for a task because they are concerned that AI could replace their job or the jobs of others.
OTHER: The respondent gives a reason for not using AI for a task, but the reason fits none of the above.

The respondent's answers may match any number of these reasons, or none at all, and one statement may support more than one reason.

Record 1 for each of the reasons that is given by the respondent, and 0 for each of the reasons that is not given by the respondent. For 1, include a short excerpt copied verbatim from the transcript that supports your choice. If you cannot point to such an excerpt, do not record 1. Do not infer reasons from their job title, role, or the tasks they perform. Also record 0 for reasons that concern only non-use of AI outside their main job, barriers they have since overcome, or for general views or concerns about AI that they do not give as reasons for their own non-use. Finally, record which of the reasons the respondent gives first in the interview.


## 2. Transcript

[Full transcript of the interview]


## 3. Formatting

Please respond with a table in CSV format, with one row for each reason:

reason,reason_indicator,reason_excerpt,first_reason_indicator
"PHYSICAL",<int>,"<str>",<int>
"INTERPERSONAL",<int>,"<str>",<int>
"AI_CAPABILITY",<int>,"<str>",<int>
"NO_BENEFIT",<int>,"<str>",<int>
"RULES_DATA",<int>,"<str>",<int>
"ACCESS",<int>,"<str>",<int>
"KNOW_HOW",<int>,"<str>",<int>
"DO_WORK_THEMSELVES",<int>,"<str>",<int>
"TRUST_ACCOUNTABILITY",<int>,"<str>",<int>
"ENVIRONMENTAL_CONCERN",<int>,"<str>",<int>
"DISPLACEMENT_CONCERN",<int>,"<str>",<int>
"OTHER",<int>,"<str>",<int>

Column reason stores the twelve reasons, reason_indicator a 0 or 1 depending on whether the reason was given by the respondent, reason_excerpt one contiguous excerpt copied verbatim from the transcript (apart from the required CSV escaping) that supports your choice if reason_indicator stores a 1, or an empty string if reason_indicator stores a 0, and first_reason_indicator a 0 or 1 depending on whether the reason was given first. Exactly one reason is marked as first if any reason is 1, none otherwise, and it must be a reason coded as 1. Enclose reason_excerpt in double quotes, and write any double quote inside it as two double quotes (""). Output only the CSV, with no other text before or after it.
\end{prompt}

\paragraph{(E) full automation}\mbox{}

\begin{prompt}
## 1. Instructions

You will analyze an excerpt from an interview transcript. Your goal is to determine whether AI fully automates a task in the respondent's main job. What counts as AI is what the respondent and the interviewer discuss as AI in the excerpt. Record 1 if there is a task that the respondent used to do themselves but no longer touches at all, because AI now handles the task 100% on its own, and 0 otherwise.


## 2. Excerpt

[The full automation question and the discussion that follows]


## 3. Formatting

Please respond in JSON format:

{"full_automation": <int>, "full_automation_excerpt": "<str>"}

Field full_automation stores 0 if the respondent does not have a task which is fully automated by AI in their main job, and 1 if the respondent does. Field full_automation_excerpt stores one contiguous excerpt copied verbatim from Section 2 (apart from the required JSON escaping) that supports your choice. Output only the JSON, with no other text before or after it.
\end{prompt}

\end{document}